\documentclass[aps,pre,twocolumn,superscriptaddress,nofootinbib,floatfix]{revtex4-2}
\usepackage[utf8]{inputenc}
\usepackage[T1]{fontenc}
\usepackage{amsmath,amssymb,bm}
\usepackage{graphicx}
\usepackage{booktabs}
\usepackage{siunitx}
\usepackage{xcolor}
\usepackage[colorlinks=true,linkcolor=blue!50!black,citecolor=blue!50!black,urlcolor=blue!50!black]{hyperref}

\newcommand{\aoa}{\alpha}
\newcommand{\Cd}{C_{D}}
\newcommand{\Cl}{C_{L}}

\usepackage[mathlines]{lineno}

\modulolinenumbers[5]
\begin{document}

\title{Stochastic flight dynamics of slender and disc-shaped projectiles: A baguette versus naan throw-off}

\author{E.~C.~P.~Breard}
\affiliation{School of GeoSciences, University of Edinburgh, Edinburgh, United Kingdom}

\date{December 26, 2026}

\begin{abstract}
We examine how geometry and spin affect the range of thrown bodies by comparing a slender baguette with a disc-shaped naan launched with identical, randomly varied velocities and directions. A reduced model, restricted to in-plane pitch and in which spin only attenuates the pitching torque, is compared with a six-degree-of-freedom rigid-body model built on the same force coefficients. At a mean launch velocity of \SI{25}{m/s} and a mean elevation of $38^{\circ}$, the two models agree on the median range of a tip-first baguette, 26.7 and \SI{26.6}{m}. For a naan with the pitching moment of a Frisbee and a nominal spin of \SI{7}{rev/s} they give 14.8 and \SI{29.2}{m}, because the moment tumbles the disc in the reduced model but makes its spin axis precess slowly in the full one. At $14^{\circ}$ the full model gives medians of \SI{34.0}{m} for the naan and \SI{23.1}{m} for the baguette, and the naan travels farther in $95\%$ of paired throws. It keeps a majority up to about $41^{\circ}$ but rarely wins without spin. This ranking persists at $14^{\circ}$ under $\pm25\%$ changes in the coefficients and for three alternative moments, whereas at $38^{\circ}$ it can reverse. A baguette rotating end over end has a narrower range distribution than a tip-first one but a shorter median for every rotation axis sampled. In outdoor throws, hardened naans released near $10^{\circ}$ travelled 40 to \SI{60}{m} or more, and baguettes released near $40^{\circ}$ at most 25 to \SI{30}{m}. The full model reaches these distances at plausible launch velocities, although velocity and spin were not measured. The pitching moment of a naan is the main unknown.
\end{abstract}

\maketitle

\section{Introduction}

The origins of this study lie not in a wind tunnel but on the wall of the Edinburgh International Climbing Arena at Ratho. This legendary establishment, carved into a disused quarry, turns out to be an underappreciated venue for fluid dynamics. A public poll there posed a deceptively simple question: \emph{What can you throw further, a naan bread or a baguette?} At the time of writing, the electorate had cast 61 votes for the naan and 37 for the baguette. The question is candid, the sample size respectable by the standards of informal quarry-side polling, and the majority verdict intuitively appealing: the naan resembles a frisbee, and everyone has seen a frisbee fly. It is the sort of question that deserves to be taken far more seriously than it was asked. As academics, we hold that every question is worth exploring, because one never knows what will come out of it: in this case, a great many crumbs and a lesson in gyroscopic precession. Our results favour the majority on one condition: the naan must be thrown like a frisbee, with spin and not too steeply. It then wins most paired throws at every launch velocity examined with the full model. Thrown without spin, it almost always loses.

We treat the question as a problem in external ballistics, the study of the flight of unpowered bodies through air. The literature on sporting projectiles ranges from the abrupt decrease in drag coefficient at the critical Reynolds number that extends the flight of a well-hit baseball \cite{frohlich1984} to the rapid deceleration and subsequent flip of a badminton shuttlecock \cite{cohen2015}. The flight of both the javelin \cite{hubbard1984data,hubbard1984sim,best1987} and the spin-stabilised flying disc \cite{hummel2003,potts2002,crowther2007} has been measured and simulated in detail. Studies of the unpowered descent of light, plate-like bodies encompass tumbling cards \cite{mahadevan1999}, fluttering free-falling plates \cite{andersen2005}, and the self-spinning descent of winged seeds (samaras) \cite{lugt1983}. Deliberately spun projectiles have their own research tradition. Boomerangs, whether returning or not, couple blade aerodynamics with rapid rotation about the axis of largest moment of inertia \cite{hess1968,azuma2004,lorenz2006}. Wind-tunnel experiments have characterised the autorotation of plates and rods \cite{smith1971,iversen1979,skews1990}, and full six-degree-of-freedom models track the flight of rod-like wind-borne debris \cite{richards2008}. The same equations underpin studies of geophysical hazards. Experimental and numerical investigations of volcanic blocks and bombs ejected during explosive eruptions have characterised their motion in flight, the dependence of drag on shape and wind, and their landing distributions \cite{taddeucci2017,bertin2017}. Some of these models already account for projectile shape and orientation, as we do here. Bread has hitherto received no comparable attention. The baguette resembles a javelin, but no hand-imparted spin can maintain its tip-first orientation. The naan resembles a discus, and spin can stabilise its orientation. When poorly thrown, both projectiles lose their orientation and tumble: the naan flutters flat like a falling card, whereas the baguette pitches end over end like a mishit club.

As a slender body of revolution, the baguette experiences the pressure-driven pitching torque common to elongated bodies, known as the Munk moment \cite{munk1924}. This torque turns the body away from tip-first flight towards a broadside orientation. Arrows counter it with feathers (fletching), whereas javelins rely on the careful placement of the centre of pressure relative to the centre of mass \cite{hubbard1984data}. A hand-thrown baguette has neither means of stabilisation. Its moment of inertia about the long axis is small, so the spin imparted by hand provides little gyroscopic stability. The tip-first orientation therefore deteriorates during flight, and most throws end with the baguette broadside or tumbling. Spin about a \emph{transverse} axis offers a different advantage. When thrown helicopter-style, like a throwing stick rotating rapidly end over end about its centre, the baguette rotates about its axis of largest moment of inertia, $mL^{2}/12$, and carries roughly ten times the angular momentum of a well-spun naan. This angular momentum does not keep the tip forward, but it resists changes in the plane of rotation. As the body passes through every orientation within that plane, it responds to the drag area averaged over a half-turn. A boomerang exploits the same gyroscopic stability, but its blades have airfoil sections that convert the sweeping motion into lift and a turning precession \cite{hess1968,azuma2004}. The blunt circular section of the baguette provides no comparable airfoil lift. A helicopter throw in the vertical plane therefore does not curve sideways in the model, and it exchanges peak range for reduced sensitivity to release attitude. The naan, by contrast, approximates a flat disc. When thrown flat and spun about its symmetry axis, its large moment of inertia gives it sufficient angular momentum to resist changes in orientation over the few seconds of flight, exactly as for a Frisbee \cite{hummel2003,crowther2007}. Without spin, an edge-first naan behaves like a fluttering plate \cite{andersen2005} and turns broadside almost immediately.

The outcome depends not only on release orientation and spin but also on the natural variability between human throws. We therefore treat the question probabilistically using a Monte Carlo approach, in which many simulations sample launch conditions from distributions representing an imperfect thrower. Each sampled set of launch conditions is applied to both projectiles, allowing their performance to be compared throw by throw. We calculate the aerodynamic forces from the instantaneous orientation throughout each flight.

Section~\ref{sec:model} develops the physical model, Sec.~\ref{sec:numerics} the numerical implementation, Sec.~\ref{sec:results} the results, and Sec.~\ref{sec:limits} the limitations.

\section{Physical model}\label{sec:model}

\subsection{State variables and equations of motion}

We treat both projectiles as rigid bodies, without resolving flapping, flexing or deformation under aerodynamic loads. Structural flexibility enters the model only through the random flutter torque introduced below. The state of each projectile is described by eight variables: position $\bm{x}=(x,y,z)$, velocity $\bm{v}$, pitch angle $\theta$, and pitch rate $\omega$. The model resolves pitch within a single vertical plane fixed at release. It does not resolve out-of-plane roll or yaw (Sec.~\ref{sec:limits}), although the influence of an initial bank angle is examined separately in Sec.~\ref{sec:bank}. These eight state variables describe four degrees of freedom rather than eight: three translational and one rotational, each paired with its rate. A freely moving rigid body, by comparison, has six degrees of freedom. Because both breads are axisymmetric, two angles describe the direction of the symmetry axis and one describes rotation about it. The reduced model solves for in-plane pitch, holds the initial bank angle fixed (then varies it in Sec.~\ref{sec:bank}), and prescribes axial spin through the decay law in Eq.~\eqref{eq:spin}. A full six-degree-of-freedom version is developed and tested in Sec.~\ref{sec:sixdof}. Wind is prescribed either as a steady uniform field $\bm{w}=(w,0,0)$ or through a standard logarithmic near-ground profile for neutral atmospheric conditions, $w(z)=w_{10}\,\ln(z/z_0)/\ln(z_{10}/z_0)$. Here $w_{10}$ is the wind velocity at \SI{10}{m} and $z_0=\SI{0.03}{m}$ is the roughness length for grass. The logarithmic wind is set to zero below $z_0$. Neither representation includes turbulent gusts. Both wind prescriptions reduce to the same case in still air, the condition used for all headline results. The relative wind is defined as $\bm{v}_r = \bm{v}-\bm{w}(z)$ and its magnitude as $s=|\bm{v}_r|$. The vertical pitch plane is fixed by the launch direction and spanned by the horizontal unit vector $\hat{\bm{c}}=(\cos\psi_0,\sin\psi_0,0)$ and $\hat{\bm{z}}$. With $u=\bm{v}_r\!\cdot\!\hat{\bm{c}}$ denoting the signed horizontal component of the relative wind within this plane, the flight-path angle is defined as
\begin{equation}
\gamma = \operatorname{atan2}\big(v_{r,z},\,u\big) \in (-\pi,\pi] ,
\label{eq:gamma}
\end{equation}
and the angle of attack is
\begin{equation}
\aoa = \theta - \gamma .
\end{equation}
The definition of $\gamma$ over the full circle, rather than the half-range $[-90^{\circ},90^{\circ}]$, allows the model to follow a projectile whose horizontal velocity reverses, as happens to some steeply thrown discs (Sec.~\ref{sec:back}). The equations governing translation are
\begin{equation}
m\dot{\bm{v}} = -m g\,\hat{\bm{z}}
- \tfrac{1}{2}\rho\, s\, [A\Cd](\aoa)\, \bm{v}_r
+ \tfrac{1}{2}\rho\, s^{2} A_f\, \Cl(\aoa)\, \hat{\bm{n}} ,
\label{eq:eom}
\end{equation}
where $\rho=\SI{1.225}{kg/m^3}$ and $\hat{\bm{n}}$ is the lift direction: the relative wind rotated by $+90^{\circ}$ within the pitch plane,
\begin{equation}
\hat{\bm{n}} = \frac{-v_{r,z}}{s_p}\,\hat{\bm{c}} + \frac{u}{s_p}\,\hat{\bm{z}},
\qquad s_p=\sqrt{u^{2}+v_{r,z}^{2}} ,
\label{eq:lifthat}
\end{equation}
which is perpendicular to the in-plane relative wind and is defined for every velocity direction, including vertical ascent and descent, except when $s_p=0$, where we set the lift to zero. The angular dependence of the side-on (crossflow) term in Eq.~\eqref{eq:drag} and of the lift follows from the force normal to a flat plate, $C_N\propto\sin\aoa$, whose components are $C_N\cos\aoa\propto\sin 2\aoa$ and $C_N\sin\aoa\propto\sin^{2}\aoa$. We choose the two amplitudes independently from measurements, so $\Cl^{\max}$ is not tied to $\Cd^{f}/2$ as it would be for a single normal force. Edge-on drag and the additional drag caused by lift enter Eq.~\eqref{eq:drag} separately. An alternative formulation obtains $\hat{\bm{n}}$ by projecting $\hat{\bm{z}}$ onto the plane perpendicular to $\bm{v}_r$. Such a formulation differs from Eq.~\eqref{eq:lifthat} by a factor $\cos\gamma$ and, more importantly, makes the horizontal component of lift depend on the direction of horizontal velocity. A model formulated in this way cannot turn the projectile around and reproduces Eq.~\eqref{eq:lifthat} only as long as the projectile travels forward.

\subsection{Geometry and aerodynamic force laws}

We idealise the baguette as a circular cylinder of length \SI{65}{cm} and diameter \SI{6}{cm}, and the naan as a flat disc of diameter \SI{25}{cm} and thickness ${\approx}\SI{1.5}{cm}$, with a face area of about three quarters of $\pi R^2$ to account for its oval outline. As the projectile pitches, the angle of attack determines the cross-sectional area presented to the airflow. The drag area therefore varies continuously during rotation. We prescribe the aerodynamic coefficients as periodic functions of $\aoa$ and refer to these functions as closures. The drag area varies smoothly between edge-on (or tip-on) and broadside orientations and includes the additional drag caused by lift,
\begin{equation}
[A\Cd](\aoa) = A_e \Cd^{e}\cos^{2}\aoa + A_f \left( \Cd^{f}\sin^{2}\aoa + \frac{\Cl^{2}}{\pi\mathcal{A}} \right) ,
\label{eq:drag}
\end{equation}
and lift combines the flat-plate law with a camber offset,
\begin{equation}
\Cl(\aoa) = \Cl^{\max}\sin 2\aoa + \Cl^{0}\,\big[1-G(H)\big]\cos\aoa ,
\label{eq:lift}
\end{equation}
where the first term of Eq.~\eqref{eq:lift} gives the lift slope at small $\aoa$ and a turnover beyond $45^{\circ}$, and the second represents lift caused by camber at zero angle of attack. The term $\Cl^{2}/(\pi\mathcal{A})$ in Eq.~\eqref{eq:drag} is the additional drag caused by generating lift. It assumes unit span efficiency and, like $\Cd^{f}$, is referenced to the face area $A_f$. The aspect ratio is $\mathcal{A}=\ell^{2}/A_f$ for the slender cylinder and, for the naan, the value $4/\pi$ of a full circular disc; using $\ell^2/A_f=1.67$ for its oval outline changes the results little (Appendix~\ref{app:closures}). The factor $\cos\aoa$ makes camber lift vanish broadside and reverse when inverted. For the naan ($\Cl^{\max}=0.9$) the implied slope $1.8\,\mathrm{rad^{-1}}$ lies within the reported Frisbee range $1.4$--$3.0\,\mathrm{rad^{-1}}$ \cite{hummel2003,potts2002}, and $\Cl^{0}=0.18$ is taken from flying-disc measurements. This camber term is multiplied by $1-G(H)$ so that it vanishes when a tumbling body averages its two faces over time; that assumption has not been measured. Appendix~\ref{app:closures} checks the resulting force law over every orientation. The naan is released at the reported flying-disc trim angle (the steady-glide angle of attack) of ${\approx}9^{\circ}$ \cite{hummel2003}. Its edge-on coefficient is referenced to rim area $A_e=Dt$: $\Cd^{e}=1.10$ corresponds to an edge drag of $A_e\Cd^{e}/A_f=0.11$ when referenced to the face area. With the drag of the camber lift the minimum is $0.114$, within the reported range $0.08$--$0.18$ \cite{hummel2003,potts2002}. Broadside coefficients follow measured values for plates and cylinders presented across the flow \cite{hoerner1965}; the baguette tip coefficient represents a blunt, rough cylinder. Table~\ref{tab:props} lists all assumed properties.

\begin{table}[b]
\caption{\label{tab:props}Projectile properties and aerodynamic parameters (reference values; mass is an adjustable input and moments of inertia scale proportionally at fixed geometry). Drag coefficients are referenced to the areas listed above them: $\Cd^{e}$ to the edge or tip area $A_e$ and $\Cd^{f}$ to the face area $A_f$. The naan's $\Cd^{e}=1.10$ on $A_e$ is equivalent to an edge drag of $0.11$ referenced to the face area. The drag caused by lift in Eq.~\eqref{eq:drag} is also referenced to $A_f$, and $\mathcal{A}$ is the aspect ratio.}
\begin{ruledtabular}
\begin{tabular}{lcc}
 & Baguette & Naan \\
\colrule
Mass $m$ (g) & 250 & 110 \\
Edge/tip area $A_e$ ($10^{-3}\,\si{m^2}$) & 2.83 & 3.75 \\
Face area $A_f$ ($10^{-2}\,\si{m^2}$) & 3.90 & 3.75 \\
$\Cd^{e}$, $\Cd^{f}$ & 0.55, 1.00 & 1.10, 1.10 \\
$\Cl^{\max}$ & 0.25 & 0.90 \\
Camber lift $\Cl^{0}$ & 0 & 0.18 \\
Aspect ratio $\mathcal{A}$ & 10.83 & 1.273 \\
Transverse inertia $I_t$ (\si{kg.m^2}) & $8.8\times10^{-3}$ & $4.3\times10^{-4}$ \\
Spin inertia $I_s$, axial (\si{kg.m^2}) & $1.1\times10^{-4}$ & $8.6\times10^{-4}$ \\
Spin inertia, transverse (\si{kg.m^2}) & $8.8\times10^{-3}$ & n/a \\
Munk coefficient $c_{m}$ & 0.010 & 0.065 \\
Constant moment $c_{m0}$ & 0 & $-0.020$ \\
Flutter diffusion $\sigma_{f}$ (\si{rad.m^{-1}.s^{-1/2}}) & 0.019 & 0.062 \\
Reference length $\ell$ (m) & 0.65 & 0.25 \\
\end{tabular}
\end{ruledtabular}
\end{table}

\subsection{Pitching moment, damping, and flutter}

The pitch dynamics contain deterministic aerodynamic and damping torques plus an effective stochastic forcing:
\begin{align}
I_t\,\mathrm{d}\omega ={}& \left[\tfrac{1}{2}\rho s^{2} A_f \ell\,\big(c_{m}\sin 2\aoa + c_{m0}\big)\, G(H) \right.\nonumber\\
&\left.- \tfrac{1}{2}\rho\, C_{r} A_f (\ell/2)^{3}\,\omega|\omega|\right]\mathrm{d}t
+ I_t\sigma_f sG(H)\,\mathrm{d}W_t .
\label{eq:pitch}
\end{align}
We represent the Munk moment \cite{munk1924} by $c_m \sin 2\aoa$ with $c_m>0$. It renders edge-first flight ($\aoa=0$) unstable and broadside flight ($\aoa=90^{\circ}$) stable, as expected for slender bodies and plates. For the naan we use a moment measured on a Frisbee, because none has been measured on bread. Frisbee pitching moments are usually fitted as $C_M = C_{M0} + C_{M\aoa}\aoa$ \cite{hummel2003}. The reference naan takes the wind-tunnel fit of Potts and Crowther \cite{potts2002}, $C_{M0}=-0.02$ and $C_{M\aoa}=0.13\,\mathrm{rad^{-1}}$ as tabulated in Ref.~\cite{hummel2003}, extended to all angles with $c_{m0}=C_{M0}$ and $c_m=\tfrac12C_{M\aoa}$. The extended moment vanishes at $\aoa=9.0^{\circ}$ (the linear fit at $8.8^{\circ}$), so it nearly vanishes at the angle of ${\approx}9^{\circ}$ at which the naan is released. It pitches the disc nose-down below that angle and nose-up above it, so the balance is unstable: without spin, any departure from it grows. A second, stable zero lies at $81.0^{\circ}$. Because $c_{m0}$ does not change sign when the disc turns over, it does net work during a complete revolution; Appendix~\ref{app:closures} shows that this has little effect on the results. We chose this fit because it is a direct measurement, because its zero matches the release angle, and because it is the weakest of the three published moments compared in Sec.~\ref{sec:sixdof}, hence the closest to that expected of a disc without a deep rim. The choice matters in the full model, and Sec.~\ref{sec:sixdof} repeats the comparison with the other two and with a small positive moment. Quadratic rotational damping with $C_r=1.0$ limits the tumbling rate, consistent with observations of freely falling plates \cite{andersen2005,lugt1983}. The final term adds random fluctuations in pitch rate to represent structural flexibility and unresolved forces associated with vortices. Here $W_t$ is a standard Wiener process. The standard deviation of the random increment is $\sigma_f sG(H)\sqrt{\Delta t}$, ensuring that its statistical effect is independent of time-step refinement. The reference amplitudes listed in Table~\ref{tab:props} are plausible modelling choices, not measurements of bread properties. Individual noisy trajectories should therefore not be interpreted as predictions. Section~\ref{sec:results} examines the sensitivity of the ensemble statistics to changes in these coefficients.

\subsection{Gyroscopic stabilisation}\label{sec:gyro}

The angular momentum associated with spin about the body axis is $H = I_s S$. Rather than integrating the spin rate, we prescribe its exponential decay:
\begin{equation}
S(t) = S_0\,e^{-t/\tau},\qquad \tau=\SI{4}{s},
\label{eq:spin}
\end{equation}
qualitatively consistent with the small measured spin-down moments of discs \cite{hummel2003}. In a full six-degree-of-freedom treatment a pitch torque applied to a fast-spinning disc slowly turns the direction of its spin axis, a motion called precession, instead of pitching the disc in a single plane \cite{crowther2007}. In the present planar model this behaviour is approximated by reducing the aerodynamic and random pitch torques by
\begin{equation}
G(H) = \frac{1}{1+(H/H_0)^{2}},\qquad H_0 = \SI{6e-3}{kg.m^2.s^{-1}} .
\label{eq:gyro}
\end{equation}
The scale $H_0$ is assumed, not measured; Appendix~\ref{app:sixdof} varies it over two decades. $G$ reduces the torques but not a pitch rate already present at release. The two projectiles differ through $I_s$. A disc spun about its symmetry axis uses its largest moment of inertia, $I_s=\tfrac12 m R^2$; at a nominal \SI{7}{rev/s}, of which \SI{5.8}{rev/s} is delivered at the reference skill (Sec.~\ref{sec:release}), the naan carries $H=3.1\times10^{-2}\,\si{kg.m^2/s}$, about five times $H_0$. As the spin decays, the attenuation weakens. A slender rod spun about its long axis has $I_s=\tfrac12 m r^2$ with $r$ small; hand-achievable spin gives $H\ll H_0$ and negligible protection, and gyroscopic stabilisation of tip-first flight would require rates far beyond what a hand can impart. We also consider spin about a \emph{transverse} axis through the centre. The moment of inertia is then $m L^2/12$, and at the same nominal rate the baguette carries $H=0.32\,\si{kg.m^2/s}$, ten times that of the naan. The body then rotates end over end, and its angular momentum resists changes in the \emph{plane} of that rotation. The helicopter release of Sec.~\ref{sec:release} sets $S_0=0$, so $G=1$ and Eq.~\eqref{eq:pitch} integrates the rotation, its damping and the Munk moment through every revolution, while the drag law of Eq.~\eqref{eq:drag} is sampled over every orientation and contributes its cycle average. The aerodynamic closure still uses the centre-of-mass relative velocity and omits the local rotational flow along the rod; Sec.~\ref{sec:heli} tests that omission. A planar model cannot test how well the plane is held; Sec.~\ref{sec:sixdof} resolves it, and Sec.~\ref{sec:heliany} releases the baguette with its rotation axis in any direction.

\subsection{Release conditions and the skill parameter}\label{sec:release}

The terms javelin, frisbee and helicopter designate only \emph{release conditions}; the equations of flight are the same for all three. We measure $\aoa$ from the orientation of smallest frontal area, so $\aoa=0$ is a tip-first baguette or an edge-on naan. In the \emph{javelin} release the baguette leaves the hand tip first with a small axial spin. In the \emph{frisbee} release the naan leaves at the steady-glide angle of attack measured for flying discs, with strong axial spin. In the \emph{helicopter} release the baguette rotates rapidly end over end about a transverse axis through its centre. The initial pitch is $\theta_0=\gamma_0+\aoa_r+\epsilon_\theta$ with $\epsilon_\theta\sim\mathcal{N}(0,\sigma_\theta^2)$, where $\gamma_0$ is the elevation of the launch velocity, and the initial pitch rate is $\omega_0=\bar\omega_0+\mathcal{N}(0,\sigma_\omega^2)$. Table~\ref{tab:release} lists these quantities. They depend on a dimensionless skill $k\in[0,1]$, from a complete novice ($k=0$) to an ideal thrower ($k=1$), which sets the orientation error, the pitch-rate noise and the fraction $0.5+0.5k$ of the nominal spin $f_s$ or rotation $f_h$ that is delivered. All spin rates quoted below are nominal: at the reference $k=0.65$, a nominal \SI{7}{rev/s} delivers \SI{5.8}{rev/s}. An unspun naan is a frisbee release with $f_s=0$. Launch velocity, elevation and scatter in launch direction are independent of $k$, so greater skill improves the release but not the throwing power. Positive $\omega_0$ corresponds to backspin; topspin lowers the median range of the helicopter throw by one percent at the steep reference release and by four percent at the flat one (Sec.~\ref{sec:heliany}).

\begin{table}[b]
\caption{\label{tab:release}Release conditions as functions of the skill $k$, with $\kappa=1-k$ and $\eta=0.5+0.5k$. The last row multiplies the flutter amplitude $\sigma_f$ of Table~\ref{tab:props}.}
\begin{ruledtabular}
\begin{tabular}{lccc}
 & Javelin & Helicopter & Frisbee \\
 & (baguette) & (baguette) & (naan) \\
\colrule
Attitude offset $\aoa_r$ & 0 & 0 & $9^{\circ}$ \\
Attitude error $\sigma_\theta$ (deg) & $2+10\kappa$ & $2+8\kappa$ & $2+8\kappa$ \\
Mean pitch rate $\bar\omega_0$ & 0 & $2\pi f_h\eta$ & 0 \\
Rate noise $\sigma_\omega$ (rad/s) & $0.4+5\kappa$ & $0.4+5\kappa$ & $0.5+2\kappa$ \\
Axial spin $S_0/2\pi$ (rev/s) & $3k$ & 0 & $f_s\eta$ \\
Flutter factor & 1 & 1 & 0.6 \\
\end{tabular}
\end{ruledtabular}
\end{table}

\subsection{Scoring}

We define range as the \emph{signed} downrange displacement at first ground contact, $R=\bm{x}_g\!\cdot\!\hat{\bm{c}}$, taken when the centre of mass, released at a height of \SI{1.8}{m}, reaches $z=0$ and obtained by interpolation within the final time step. A disc that travels backwards over the thrower's head thus receives a negative score, as any reasonable adjudicator would agree. Impact is assumed perfectly inelastic (restitution $e=0$, no roll-out). In golf terms, the score is carry. We assume that bread landing on turf stays close to its first point of contact.

\section{Numerical implementation}\label{sec:numerics}

We integrate the deterministic part of the eight-dimensional system using the classical fourth-order Runge--Kutta scheme \cite{press2007} with $\Delta t=\SI{6}{ms}$. After each deterministic step, we add the random term in Eq.~\eqref{eq:pitch} using the Euler--Maruyama method: $\omega_{n+1}=\omega_{n+1}^{\rm RK4}+\sigma_f sG\sqrt{\Delta t}\,Z_n$ with $Z_n\sim\mathcal{N}(0,1)$. A script distributed with the code verifies the actual simulation equations against two analytical solutions. First, when aerodynamics is disabled, the computed state follows a vacuum parabola with relative errors of ${\sim}10^{-15}$ and, with the landing time located by bisection, reproduces the exact range from a \SI{1.8}{m} release to a relative error of $7\times10^{-14}$. Second, for one-dimensional vertical fall with quadratic drag, the exact solution is $v(t)=v_t\tanh(gt/v_t)$ with $v_t=\sqrt{2mg/\rho C_D A}$. Reducing the time step from 192 to \SI{6}{ms} lowers the velocity error from $1.7\times10^{-4}$ to $1.1\times10^{-10}$\,\si{m/s}. The convergence order over the last three refinements is $4.0$, as expected for the method, and the position error at the production time step of \SI{6}{ms} is $3\times10^{-10}$\,\si{m}. The lift direction of Eq.~\eqref{eq:lifthat} coincides with the standard normalised projection in forward flight (Sec.~\ref{sec:back}): in a deterministic ensemble without flutter, the landing positions predicted with the two differ by less than $6\times10^{-5}$\,\si{m} for every trajectory that remains forward-going. The helicopter release has the fastest rotation. At \SI{14}{rev/s}, twice the reference rate, halving the time step three times changes the planar position after two seconds of flight by $5\times10^{-5}$\,\si{m}. For the six-degree-of-freedom simulations of Sec.~\ref{sec:sixdof} at 7--\SI{14}{rev/s}, the ranges change by less than \SI{2}{mm} between $\Delta t=6$ and \SI{0.75}{ms}. For a fixed noisy naan release, ensembles at $\Delta t=12$, 6 and \SI{3}{ms} yield medians within \SI{0.02}{m} of one another. A time step of \SI{6}{ms} also resolves the fastest changes in the pitch rate of the unspun naan ($|\dot\omega|\lesssim 700\,\si{rad/s^2}$ at \SI{25}{m/s}). Finally, we detect ground crossing from a change in the sign of $z$ and interpolate the impact point linearly within the step.

For each Monte Carlo trial, we sample the launch-velocity magnitude ${\sim}\mathcal{N}(\bar v,\sigma_v^2)$, elevation ${\sim}\mathcal{N}(\bar\gamma_0,\sigma_{\gamma_0}^2)$ and azimuth ${\sim}\mathcal{N}(0,\sigma_\psi^2)$. Unless stated otherwise, $\bar v=\SI{25}{m/s}$, $\sigma_v=\SI{3}{m/s}$, $\sigma_{\gamma_0}=8^{\circ}$, $\sigma_\psi=6^{\circ}$, $k=0.65$, $f_s=\SI{7}{rev/s}$. In each trial \emph{both} projectiles receive the same launch velocity and direction, while orientation and flutter are sampled independently. We denote by $P$, or $P(\text{naan}>\text{baguette})$, the fraction of pairs in which the naan travels farther. The main distributions of the reduced model comprise $N=10^{5}$ paired trials, giving binomial standard errors below $0.2$ percentage points, and those of the full model $2\times10^{4}$. Parameter sweeps typically use $1.5\times10^{3}$--$1.5\times10^{4}$ trials per point. A deterministic pseudorandom generator with the published default seed 20260811 ensures bit-for-bit reproducibility of every dataset, and an environment variable allows independent seeds. We reuse the same random draws across model variants in sensitivity tests to reduce sampling noise in their differences. The core four-degree-of-freedom implementation comprises approximately 150 lines of dependency-free JavaScript and uses the same equations as the browser simulator. Any flight still airborne after \SI{10}{s} is reported as a failed integration; no production trajectory reached this limit.

\section{Results}\label{sec:results}

The first eleven subsections use the reduced model, with sweeps of the full model added where stated. Section~\ref{sec:sixdof} compares the two models directly. For the spinning naan they disagree, and there we rely on the full model. The reduced model is also called planar or 4-DOF below, and the full model 6-DOF.

\subsection{Flight regimes}

\begin{figure*}[t]
\includegraphics[width=\textwidth]{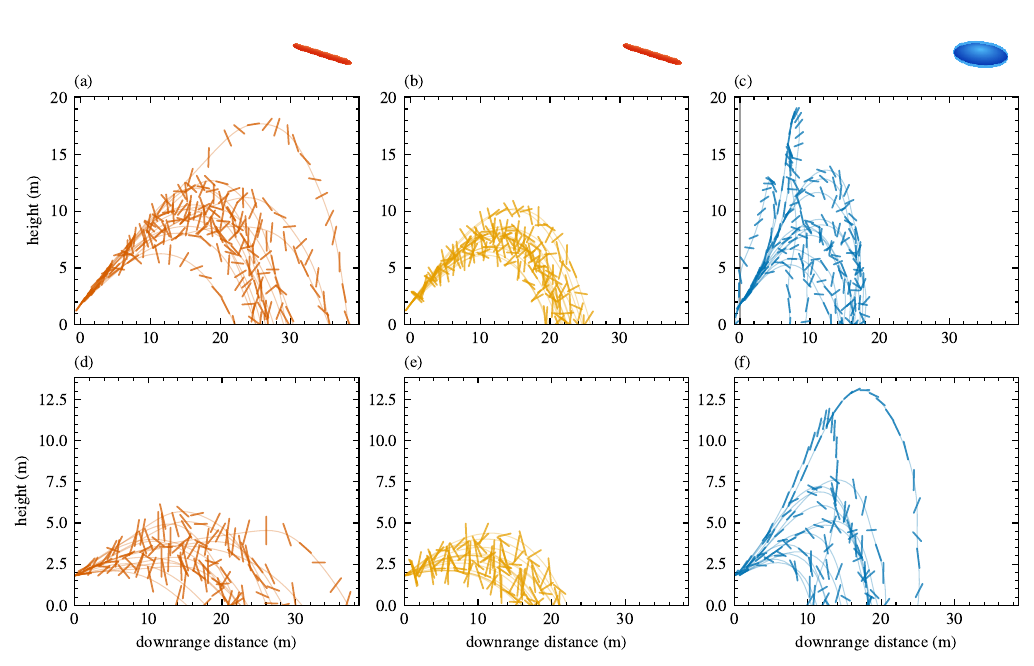}
\caption{\label{fig:traj}Sample trajectories (fourteen per panel) with orientation ticks, arranged as a matched grid: baguette javelin release in the left column, baguette helicopter release in the centre, naan frisbee release on the right, steep release ($38^{\circ}$) in the top row and flat release ($14^{\circ}$) in the bottom row. The three panels within each row share their launch-velocity and elevation draws and their axes. Each tick is the body drawn at its instantaneous pitch; ticks are drawn at intervals of approximately \SI{0.19}{s} with phase staggered between trajectories. Icons above the top row show the idealised geometries. Launch: $v\sim\mathcal{N}(25,2^2)\,\si{m/s}$, skill $k=0.8$. These illustrative draws use higher skill and narrower velocity scatter than the headline ensembles; plotted-sample medians are 27.3, 22.4 and \SI{15.2}{m} at $38^{\circ}$ and 22.5, 18.1 and \SI{16.8}{m} at $14^{\circ}$. All panels use the reduced model.}
\end{figure*}

Figure~\ref{fig:traj} compares the trajectories of the javelin-thrown baguette, the helicopter-thrown baguette and the spun naan at both reference release angles. Orientation ticks show the instantaneous attitude of each projectile, and all three panels in each row use the same fourteen draws of launch velocity and elevation. (a)~The javelin-thrown baguette initially aligns closely with its flight path, but this alignment is short-lived. As the trajectory curves beneath the body, the Munk moment converts the growing $\aoa$ into pitch rate. The baguette typically passes $\aoa=60^{\circ}$ after one fifth of the flight (median over trials), before reaching its highest point, and then tumbles. (b)~For the helicopter-thrown baguette, the orientation ticks are distributed almost uniformly around the circle, the median plotted flight completes nearly four full rotations, and the fourteen trajectories form a bundle only a few metres wide. The release attitude matters little because the body leaves it within a tenth of a second. (c)~At the same release angle, the spun naan climbs, loses its glide attitude in the planar model and falls steeply within \SI{18}{m}. In a few trials it turns beyond the vertical and glides back towards the release point. Section~\ref{sec:back} examines these returns.

The bottom row repeats the comparison at $14^{\circ}$. (d)~The javelin-thrown baguette keeps its orientation for one third of the flight instead of one fifth, but the flight is shorter and the median range falls. (e)~The helicopter release repeats the pattern of (b) with less altitude and slightly less range. (f)~The naan gains less from the flatter release than its shape suggests. Thrown flat and fully spun, it produces about six times its own weight in lift at \SI{25}{m/s}. This lift turns the flight path upward, the angle of attack falls below its steady-glide value, and the moment then pitches the disc nose-down. The planar model has no sideways rotation into which spin could divert this torque (Sec.~\ref{sec:limits}), so the disc turns over early: the median plotted highest point is \SI{5.0}{m}, against \SI{3.7}{m} for a drag-free point mass released identically, and the longest of the fourteen throws reaches \SI{25.0}{m}. Section~\ref{sec:sixdof} shows that this early loss of attitude comes from confining the torque to one plane. The unspun naan is not shown; it turns broadside within a few tenths of a second, like a falling plate \cite{andersen2005}, and appears as the zero-spin limit of Fig.~\ref{fig:spin}.

\subsection{Range distributions}

\begin{figure*}[t]
\includegraphics[width=\textwidth]{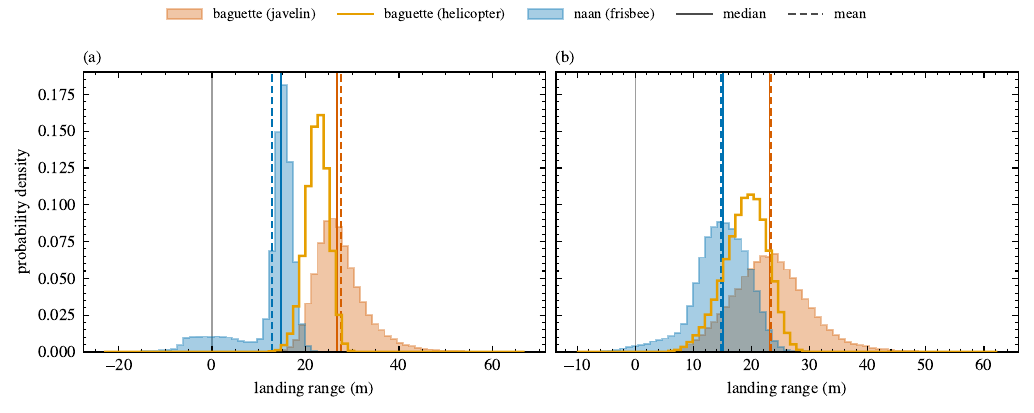}
\caption{\label{fig:dist}Landing-range distributions in the reduced model for $10^{5}$ paired throws at steep (a) and flat (b) mean release angles. Range is signed downrange displacement, so negative values are landings behind the release point (thin grey line). Vertical solid lines mark medians and dashed lines means.}
\end{figure*}

The landing-range distributions from $10^{5}$ paired throws are shown in Fig.~\ref{fig:dist}, with their statistics summarised in Table~\ref{tab:results}. In this model the baguette wins at both angles. At $\bar\gamma_0=38^{\circ}$ its median is \SI{26.7}{m} against \SI{14.8}{m} for the naan, which wins $0.13\pm0.01\%$ of pairs; at $\bar\gamma_0=14^{\circ}$ the medians are 23.1 and \SI{15.0}{m} and the naan wins $11.66\pm0.10\%$. These probabilities are specific to the reduced four-degree-of-freedom model. In the full model the naan wins most pairs at both angles (Sec.~\ref{sec:sixdof}).

The steep naan distribution has two parts [Fig.~\ref{fig:dist}(a)]: a narrow peak near \SI{15}{m} and a low shoulder around the release point, made of discs that turned back during flight. The shoulder lowers the mean (\SI{12.9}{m}) below the median: $12.6\%$ of throws land short of \SI{5}{m} and $7.7\%$ behind the thrower. The baguette distribution has one peak and is strictly positive, with a minimum of \SI{10.3}{m} across $10^{5}$ steep throws, against \SI{-23.1}{m} for the naan.

The helicopter release, overlaid in Fig.~\ref{fig:dist} and summarised in Table~\ref{tab:heli}, occupies the gap between the two: a steep-release median of \SI{22.6}{m}, fifteen percent below the javelin's, with an interquartile range of \SI{3.3}{m} against the javelin's \SI{6.3}{m}. Its distribution has short tails: across $10^{5}$ steep throws the longest reaches \SI{31.9}{m}, because no flight stays aligned, and the shortest \SI{9.9}{m}. The naan out-throws the helicopter baguette in $0.47\%$ of steep pairs and $20.1\%$ of flat ones, more often than it beats the javelin but still a minority at both angles.

\begin{table}[b]
\caption{\label{tab:results}Summary statistics of the headline configurations in the reduced model ($10^{5}$ paired trials each; baguette javelin release, naan frisbee release at $f_s=\SI{7}{rev/s}$, $k=0.65$). $P$ is the paired probability that the naan out-throws the baguette, with binomial standard error.}
\begin{ruledtabular}
\begin{tabular}{lcccc}
 & \multicolumn{2}{c}{$\bar\gamma_0=38^{\circ}$} & \multicolumn{2}{c}{$\bar\gamma_0=14^{\circ}$}\\
 & baguette & naan & baguette & naan \\
\colrule
Median (m) & 26.7 & 14.8 & 23.1 & 15.0 \\
Mean (m) & 27.5 & 12.9 & 23.3 & 14.7 \\
Interquartile range (m) & 6.3 & 3.2 & 8.2 & 6.0 \\
Maximum (m) & 66.9 & 31.8 & 62.3 & 41.5 \\
Minimum (m) & 10.3 & $-23.1$ & 4.4 & $-10.1$ \\
 Landings behind release & 0\% & 7.7\% & 0\% & 1.1\% \\
$P(\text{naan wins})$ & \multicolumn{2}{c}{$0.13\pm0.01\%$} & \multicolumn{2}{c}{$11.66\pm0.10\%$} \\
\end{tabular}
\end{ruledtabular}
\end{table}

\begin{table}[b]
\caption{\label{tab:heli}The helicopter release beside the reference releases of Table~\ref{tab:results}, in the reduced model ($10^{5}$ trials at each angle, sharing their launch draws with a javelin baguette and a frisbee naan; $f_h=\SI{7}{rev/s}$, $k=0.65$).}
\begin{ruledtabular}
\begin{tabular}{lcc}
 & $\bar\gamma_0=38^{\circ}$ & $\bar\gamma_0=14^{\circ}$ \\
\colrule
Median (m) & 22.6 & 19.2 \\
Interquartile range (m) & 3.3 & 5.0 \\
Minimum / maximum (m) & 9.9 / 31.9 & 4.8 / 30.8 \\
Median rotations per flight & 3.8 & 3.0 \\
Landings behind release & 0\% & 0\% \\
$P(\text{naan}>\text{helicopter})$ & $0.47\pm0.02\%$ & $20.10\pm0.13\%$ \\
$P(\text{helicopter}>\text{javelin})$ & $2.76\pm0.05\%$ & $17.22\pm0.12\%$ \\
\end{tabular}
\end{ruledtabular}
\end{table}

\subsection{The winner depends on the release angle}

\begin{figure*}[t]
\includegraphics[width=\textwidth]{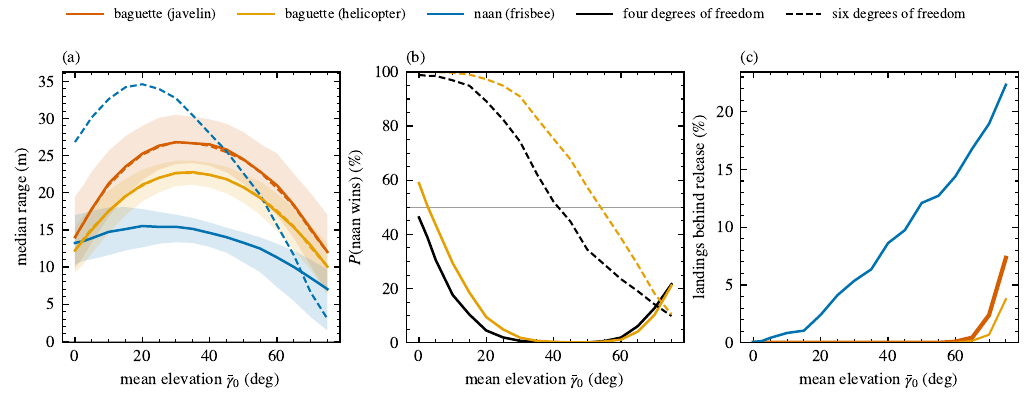}
\caption{\label{fig:angle}Launch-angle sweep, extending down to a horizontal release ($4\times10^{3}$ paired throws per point). (a) Median range for all three releases, with interquartile bands of the reduced model; dashed curves repeat the sweep in the six-degree-of-freedom model on shared draws, and the thin grey line marks the release point. (b) Paired win probability of the naan against the javelin (black) and helicopter (amber) baguette in both models; against the javelin the naan never wins most throws in the reduced model and does so below about $41^{\circ}$ in the full one. (c) Fraction of throws landing behind the release point (reduced model).}
\end{figure*}

Figure~\ref{fig:angle} varies the mean release angle from horizontal upward. Drag shifts the baguette's best angle below the $45^{\circ}$ vacuum value and creates a broad optimum over $30$--$35^{\circ}$ (median \SI{26.8}{m}); its loss of alignment late in flight also contributes. In the reduced model the naan's median range changes little with release angle, from \SI{13.2}{m} at horizontal to a maximum of about \SI{15.6}{m} near $20^{\circ}$--$25^{\circ}$, and falls to \SI{7.0}{m} at $75^{\circ}$. It never wins most throws: its largest share at the reference spin is $46.2\pm0.4\%$ of paired throws in an additional $2\times10^4$-trial horizontal ensemble, and the share stays below $1\%$ between $30^{\circ}$ and $55^{\circ}$. The baguette's horizontal-release median, \SI{14.1}{m}, remains close to the \SI{15.1}{m} drag-free point-mass value. A downward release raises the naan's share to $76\%$ at $-10^{\circ}$, but only because the slender body is then thrown into the ground; the plotted sweep therefore stops at horizontal.

The helicopter curve in Fig.~\ref{fig:angle}(a) runs parallel to the javelin's roughly four metres below it, with a broad optimum of \SI{22.8}{m} over $30^{\circ}$--$40^{\circ}$, slightly steeper than the javelin's because there are no aligned low-drag flights to reward a flat trajectory, and with the narrowest interquartile band in the panel. Against the helicopter the reduced-model naan wins most throws only below about $3^{\circ}$ [Fig.~\ref{fig:angle}(b)]. The helicopter throw never lands behind the thrower below $65^{\circ}$, and does so in $3.8\%$ of throws at $75^{\circ}$ against the javelin's $7.4\%$ [Fig.~\ref{fig:angle}(c)].

The dashed curves in Figs.~\ref{fig:angle}(a) and (b) repeat the entire sweep in the six-degree-of-freedom model, every point sharing its launch and release draws with a paired planar run (Sec.~\ref{sec:sixdof}). For the baguette the two models agree at every angle, the largest difference between medians being \SI{0.3}{m} for the javelin and \SI{0.01}{m} for the helicopter. Because the two share their force closure, this agreement checks the implementation and the rotational kinematics, not the aerodynamics. For the naan the paired median rises from 13.1 to \SI{26.8}{m} at horizontal release and reaches a maximum of \SI{34.6}{m} near $20^{\circ}$. It wins $99\%$ of paired throws against the javelin at horizontal release, $89\%$ at $20^{\circ}$ and $74\%$ at $30^{\circ}$, and crosses $50\%$ near $41^{\circ}$; against the helicopter the crossing lies near $54^{\circ}$. The gain in median range is 18 to \SI{19}{m} between $10^{\circ}$ and $20^{\circ}$, halves by $50^{\circ}$ and vanishes between $65^{\circ}$ and $70^{\circ}$. Table~\ref{tab:optima} collects the optimum of each release. The baguette optima are the same in both models and the naan's is not. With each bread thrown at its best angle, the reduced model puts the javelin-thrown baguette \SI{11}{m} ahead and the full model puts the naan \SI{8}{m} ahead.

\begin{table}[b]
\caption{\label{tab:optima}The best mean launch angle for each release at the reference launch velocity, and the median range there, in the reduced and full models ($5^{\circ}$ grid, $4\times10^{3}$ throws per point). All three optima are broad. The reduced values come from the runs paired with the full model and differ from the solid curves of Fig.~\ref{fig:angle}, an independent ensemble, by up to about \SI{0.1}{m}.}
\begin{ruledtabular}
\begin{tabular}{lccc}
Release & Best angle & Reduced & Full \\
\colrule
Baguette, javelin & $30^{\circ}$--$35^{\circ}$ & \SI{26.9}{m} & \SI{26.8}{m} \\
Baguette, helicopter & $30^{\circ}$--$40^{\circ}$ & \SI{22.7}{m} & \SI{22.7}{m} \\
Naan, frisbee & $15^{\circ}$--$25^{\circ}$ & \SI{15.6}{m} & \SI{34.6}{m} \\
\end{tabular}
\end{ruledtabular}
\end{table}

\subsection{Flights that return behind the thrower}\label{sec:back}

Some simulated discs land behind the thrower [Fig.~\ref{fig:angle}(c)]. For the spun naan, the fraction of such flights increases from $0.4\%$ at $5^{\circ}$ to $5.4\%$ at $30^{\circ}$, $9.8\%$ at $45^{\circ}$ and $22\%$ at $75^{\circ}$. No baguette lands behind the release point below $60^{\circ}$, and the fraction reaches $7.4\%$ at $75^{\circ}$. Unlike the returning naan, these nearly vertical throws fall rather than glide back towards the thrower.

To delve into the mechanism responsible for these returns, we examine individual trajectories. During the ascent the lift of a disc at positive $\aoa$ turns the flight path upward, and its horizontal component points back towards the thrower. In the returning flights the residual pitching moment and the release pitch rate also rotate the disc nose-up, so $\aoa=\theta-\gamma$ stays positive while $\gamma$ increases. The flight path passes through the vertical, $\gamma=90^{\circ}$, while the disc is still climbing, and the disc then flies backwards. Among the returning flights in the $\bar\gamma_0=70^{\circ}$ ensemble ($19\%$ of trials), the median reaches only \SI{0.5}{m} downrange before reversing at an altitude of \SI{5.4}{m}. It reaches its highest point at \SI{15.3}{m}, by which time it is already \SI{3.8}{m} behind the thrower, and lands \SI{7.8}{m} behind after \SI{4.0}{s}. The furthest five percent land at least \SI{19.7}{m} behind the thrower. In the full model such returns need a steeper throw: of $2\times10^{3}$ naans, one lands behind the thrower at $45^{\circ}$, against $2\%$ at $60^{\circ}$, $18\%$ at $70^{\circ}$ and $36\%$ at $75^{\circ}$. Both models thus produce returns, but at different angles.

Returning flights also distinguish two formulations of the lift direction. A common one for planar glide projects the vertical onto the plane normal to the relative wind, $\hat z-(\hat z\cdot\hat v_r)\hat v_r$. It has two shortcomings. Without normalisation, the magnitude of the projection is $|\cos\gamma|$, so lift decreases as the flight path steepens and vanishes in vertical flight. The resulting error in the lift term is exactly $1-|\cos\gamma|$, amounting to $13\%$ at $\gamma=30^{\circ}$ and $50\%$ at $60^{\circ}$. Across a grid of forward-going states, this error changes the total aerodynamic acceleration by as much as $91\%$ of its magnitude. With normalisation, the expression becomes exactly $\mathrm{sgn}(u)\,\hat n$ and agrees with Eq.~\eqref{eq:lifthat} to machine precision (maximum relative difference $2\times10^{-14}$ across the same $8.7\times10^{4}$ forward-going states). However, the normalised projection changes sign as soon as the projectile moves backwards, which reverses the lift on a returning disc. Ballistics models that resolve orientation and permit steep launches should be checked for this limitation.

\subsection{Gyroscopic stabilisation quantified}

\begin{figure*}[t]
\includegraphics[width=\textwidth]{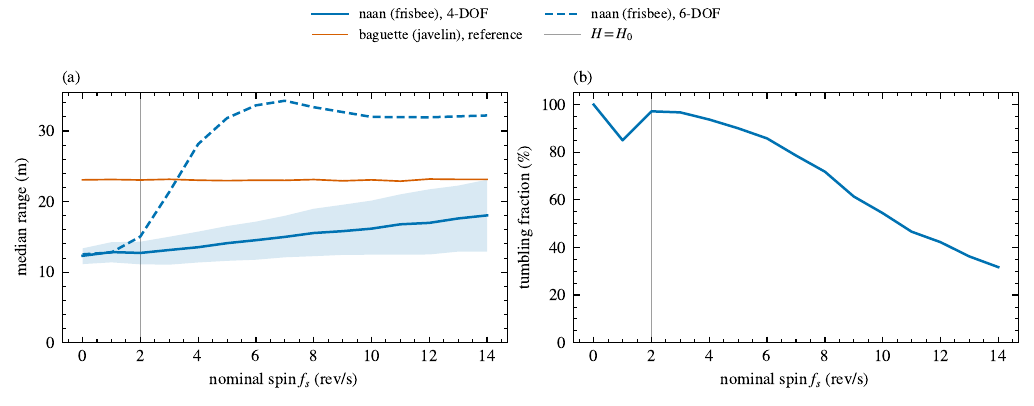}
\caption{\label{fig:spin}Spin sweep for the naan at $\bar\gamma_0=14^{\circ}$ ($4\times10^{3}$ paired throws per point). (a) Median range of the naan, with its interquartile band, and of the baguette reference (thin line), in the reduced model; the dashed curve is the naan median in the full model ($2\times10^{3}$ throws per point). The grey vertical line marks the lowest sampled spin at which $H\ge H_0$ at release. Spin values are nominal. (b) Fraction of naan flights accumulating more than $180^{\circ}$ of net pitch rotation.}
\end{figure*}

\begin{figure}[t]
\includegraphics[width=\columnwidth]{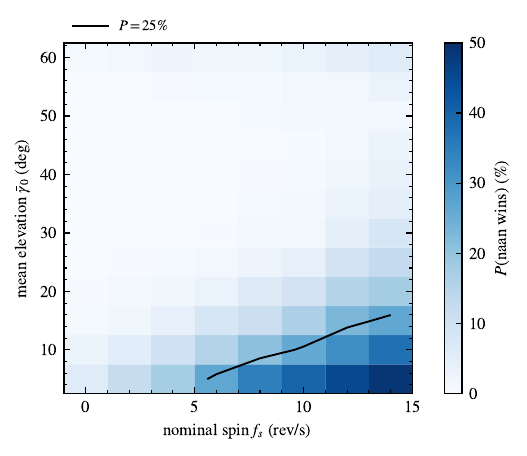}
\caption{\label{fig:heat}Paired win probability over the release-spin/release-angle plane ($1.5\times10^{3}$ throws per cell). Reduced model; the black contour marks $25\%$.}
\end{figure}

Figure~\ref{fig:spin} varies the nominal spin of the flat-released naan. In the reduced model spin attenuates the torque and the flutter and also restores the camber lift, so the sweep combines these effects. The median range rises from \SI{12.3}{m} without spin to \SI{18.1}{m} at \SI{14}{rev/s}, the tumbling fraction falls from $99.9\%$ to $31.8\%$, and the win probability rises from $1.1\%$ to $29.6\%$. Figure~\ref{fig:heat} combines spin and angle: the sampled reduced-model share does not exceed $49\pm1\%$, reached at $5^{\circ}$ and \SI{14}{rev/s}, and it exceeds one quarter only above about \SI{5.5}{rev/s} at $5^{\circ}$ and only at the fastest sampled spin near $16^{\circ}$.

The full model of Sec.~\ref{sec:sixdof} depends more strongly on spin (dashed curve in Fig.~\ref{fig:spin}; $2\times10^{3}$ pairs per point). At the flat release the two models agree without spin, but the full-model median climbs to \SI{28.1}{m} at \SI{4}{rev/s} and \SI{34.3}{m} at \SI{7}{rev/s}. The naan wins $2.5\%$ of pairs without spin, $33\%$ at \SI{3}{rev/s}, $79\%$ at \SI{4}{rev/s} and at least $86\%$ from 5 to \SI{14}{rev/s}. At the steep release it never wins without spin and wins half or more of the pairs only between about 5 and \SI{8}{rev/s}, with a maximum of $58\%$ at \SI{7}{rev/s} and $19\%$ at \SI{14}{rev/s}. The naan therefore starts to win most flat throws between a nominal 3 and \SI{4}{rev/s}, or about 2.5 to \SI{3.3}{rev/s} delivered. In a steep throw, spin beyond the reference value reduces its share.

\subsection{The helicopter throw: cycle averaging and its limits}\label{sec:heli}

\begin{figure*}[t]
\includegraphics[width=\textwidth]{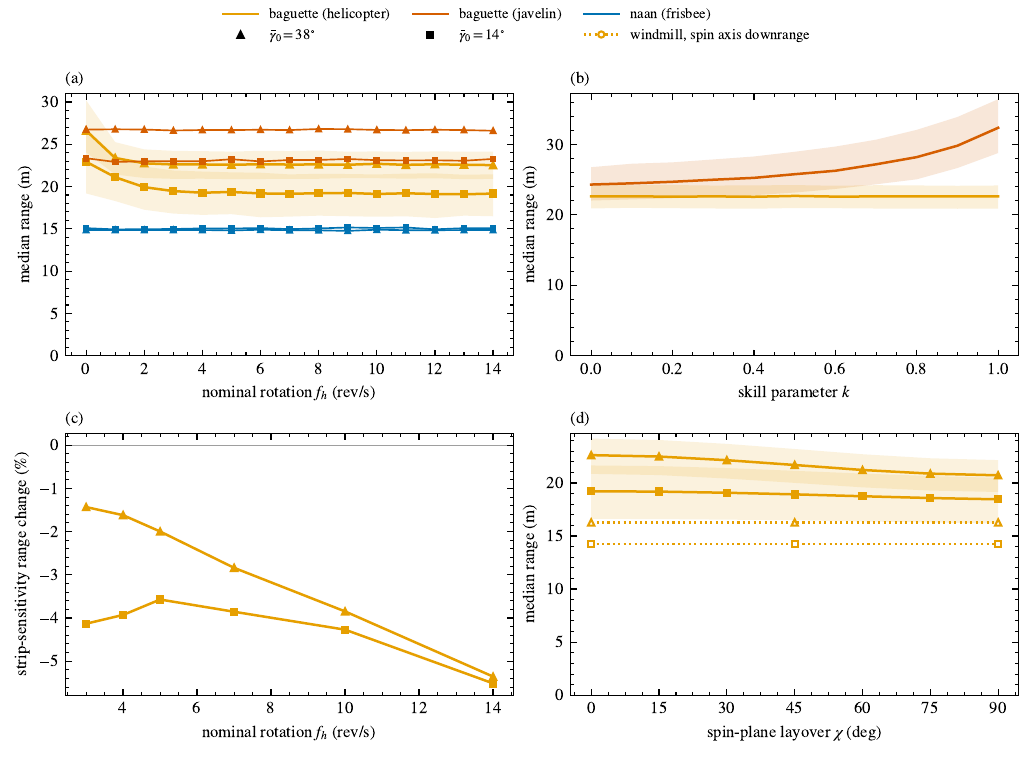}
\caption{\label{fig:heli}The helicopter release. (a)~Median range against the nominal release rotation $f_h$ at both reference elevations, marked by symbol ($4\times10^{3}$ paired triples per point; bands interquartile; thin lines the javelin-baguette and frisbee-naan references from the same launch draws). (b)~Median range against the skill parameter $k$ at $\bar\gamma_0=38^{\circ}$ ($6\times10^{3}$ pairs per point). (c)~Change in median range when the cycle-averaged drag of quasi-steady strips includes the local $\boldsymbol{\Omega}\times\mathbf{r}$ velocity, relative to the reference force law ($4\times10^{3}$ throws per point). It is shown only where averaging is established and is not a validated correction. (d)~Median range in the six-degree-of-freedom model as the spin plane is laid over from vertical cartwheel ($\chi=0$) to flat sidearm ($\chi=90^{\circ}$; $3\times10^{3}$ throws per point, paired across layovers). Dotted lines: the windmill orientation, spin axis downrange (Sec.~\ref{sec:sixdof}).}
\end{figure*}

Figure~\ref{fig:heli}(a) sweeps the release rotation rate $f_h$ with the force laws of Sec.~\ref{sec:model}. From 2 to \SI{14}{rev/s} the steep-release median stays inside a \SI{0.2}{m} band and the flat-release median inside \SI{0.4}{m}, while the interquartile range, \SI{6.2}{m} for an unspun release, saturates near \SI{3.3}{m} by \SI{3}{rev/s}. Between one and two deliberate revolutions per flight are enough to establish averaging, and the median headline flight completes 3.8 (Table~\ref{tab:heli}). The zero-rotation limit is simply a noisy javelin throw and reproduces its statistics. Varying the rotational damping coefficient $C_r$ over a fourfold span changes the medians by $0.7\%$. Once the body sweeps the attitude circle, the model responds chiefly to the cycle-averaged drag area, $\tfrac12 A_e\Cd^{e}+A_f\big(\tfrac12\Cd^{f}+\Cl^{\max\,2}/(2\pi\mathcal{A})\big)\approx\SI{0.020}{m^2}$ (Appendix~\ref{app:closures}). This is $52\%$ of the broadside value and thirteen times the tip-first one.

Figure~\ref{fig:heli}(b) varies the model's skill parameter. Across that axis the helicopter median moves by less than \SI{0.15}{m}, while the javelin median climbs from \SI{24.3}{m} at $k=0$ to \SI{32.4}{m} at $k=1$. The javelin therefore keeps the higher median at every sampled value: its early aligned phase adds distance even when it ends in a tumble. At $k=0$ it loses one paired throw in five to the helicopter ($19.8\%$) and carries a $41\%$ wider interquartile range; at $k=0.65$ it loses one in thirty-six. In the $10^{5}$-trial ensemble of Table~\ref{tab:heli} its shortest landing is \SI{7.0}{m} against the helicopter's \SI{9.9}{m} (\SI{10.3}{m} in the independent ensemble of Table~\ref{tab:results}). These are sample extrema, not bounds. Moreover, $k$ changes release-attitude error, pitch-rate noise and delivered rotation, but not launch-velocity or elevation quality. The helicopter throw is therefore insensitive to the modelled execution errors at equal launch velocity, which does not make it independent of the thrower.

The force law has a more important limitation. In both models the aerodynamic force uses the centre-of-mass relative velocity and instantaneous orientation, but not the local rotational velocity $\boldsymbol{\Omega}\times\mathbf{r}$ along the \SI{65}{cm} rod. The initial ratio of tip velocity to flight velocity, $\lambda=|\Omega|L/(2V)$, is about $0.47$ at the reference \SI{7}{rev/s} and $0.94$ at \SI{14}{rev/s}, so the omission is not asymptotically small. In Fig.~\ref{fig:heli}(c) we therefore calculate the drag along rotating strips. Each spanwise strip sees its local normal velocity, and the cycle average is normalised to recover the $\sin^{2}\aoa$ face drag at $\lambda=0$. The resulting face-drag multiplier is $1.08$ at the reference rate and $1.32$ at \SI{14}{rev/s}. At \SI{7}{rev/s} this changes the steep median from 22.59 to \SI{21.95}{m} and the flat median from 19.23 to \SI{18.49}{m}; at \SI{14}{rev/s} both reductions are about $5.5\%$. These are first-order sensitivities, not corrections or validation, because no bread-specific rotating-rod coefficients are available. A physical end-gripped release adds another vector constraint, $\mathbf{v}_{\rm cm}=\mathbf{v}_{\rm hand}-\boldsymbol{\Omega}\times\mathbf{r}$; its attitude, velocity direction and energy budget must be measured together. We do not model such a release.

Two further caveats bound these results. First, the quasi-steady moment closure cannot sustain autorotation: at constant relative velocity the $\sin 2\aoa$ moment does no net work over a cycle, so the released rotation decays rather than settling at a finite $\lambda$. Experiments on freely rotating plates and non-circular cylinders show that wake coupling can sustain or damp rotation depending on geometry and operating point \cite{smith1971,iversen1979,lugt1980,skews1990}. A real baguette could therefore retain its averaging longer than this model predicts, or lose it sooner; the sign is not known. Second, the plane of rotation is held fixed by construction in the planar model. Whether angular momentum holds it, and how other spin-plane orientations change the range, are questions for the resolved rotational dynamics of Secs.~\ref{sec:sixdof} and \ref{sec:heliany} [Fig.~\ref{fig:heli}(d)].

\subsection{How hard the bread is thrown}\label{sec:speed}

\begin{figure}[t]
\includegraphics[width=\columnwidth]{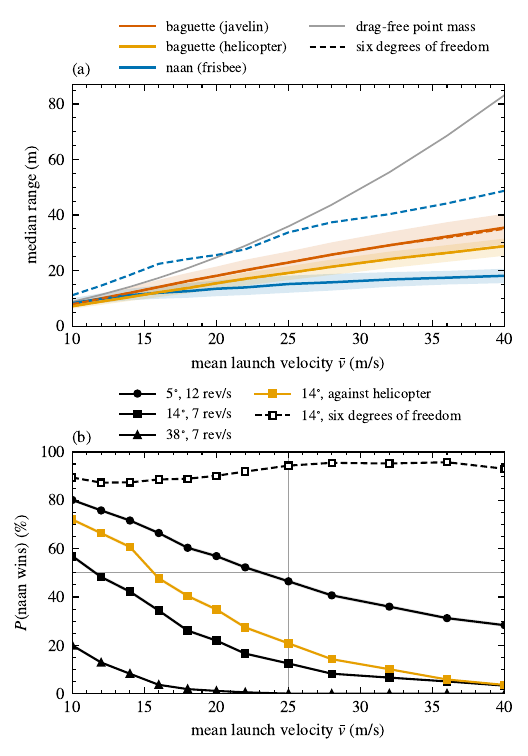}
\caption{\label{fig:speed}Dependence on how hard the bodies are thrown ($4\times10^{3}$ paired throws per point; velocity scatter held at $12\%$ of the mean). (a) Median range at the flat release ($\bar\gamma_0=14^{\circ}$, \SI{7}{rev/s}), with interquartile bands and the drag-free point-mass range for reference. (b) Paired win probability against mean launch velocity for three release protocols against the javelin baguette (black) and one against the helicopter baguette (amber), with binomial standard-error bands; markers give the mean launch angle; the dashed curve repeats the flat protocol in the six-degree-of-freedom model, in which no reversal occurs within the swept range. The vertical line marks the reference throw used elsewhere in this paper.}
\end{figure}

All distances reported hitherto refer to a reference throw with a mean launch velocity of \SI{25}{m/s} and \SI{3}{m/s} of scatter. Figure~\ref{fig:speed} varies the mean launch velocity from 10 to \SI{40}{m/s} for three release protocols, keeping the velocity scatter at the reference $12\%$ of the mean so that only the strength of the throw changes.

The median range of the baguette grows almost in proportion to launch velocity. Power-law fits across the sweep give exponents of $1.08$ for the flat release, $0.98$ for the steep release and $1.05$ for the flattest release with strong spin. In the reduced model the corresponding exponents for the naan are $0.54$, $0.69$ and $0.61$. Between 10 and \SI{40}{m/s}, the median range of the flat-released naan increases by only \SI{9.8}{m}, compared with \SI{27.5}{m} for the baguette. At the flat release, the planar naan wins $56.9\pm0.8\%$ of paired throws at \SI{10}{m/s}, $42.2\pm0.8\%$ at \SI{14}{m/s}, $12.5\pm0.5\%$ at \SI{25}{m/s} and $3.3\pm0.3\%$ at \SI{40}{m/s}. The ranking thus reverses between 10 and \SI{12}{m/s}. At $5^{\circ}$ with \SI{12}{rev/s} of spin, the naan leads at every sampled launch velocity below about \SI{23}{m/s}, winning $80.1\pm0.6\%$ of pairs at \SI{10}{m/s}. At the steep release, its win probability decreases from $20.0\pm0.6\%$ to less than $0.1\%$ across the sweep.

In the planar model, a faster disc climbs higher and turns further but gains little range. Across the flat-release sweep, the median maximum altitude increases from \SI{2.7}{m} to \SI{5.5}{m} and the accumulated pitch rotation from $83^{\circ}$ to $391^{\circ}$, yet the median range increases only from \SI{8.3}{m} to \SI{18.1}{m}. The aerodynamic moment scales with $v^{2}$, while the axial angular momentum $H=I_sS$ remains fixed by the imposed spin, so a faster disc loses its attitude sooner. The full model does not show this penalty.

The helicopter median is nearly proportional to launch velocity at the flat release, with a fitted exponent of $1.01$, reaching \SI{28.8}{m} at \SI{40}{m/s}, still $18\%$ under the javelin. Against the helicopter the reduced-model naan takes $72\%$ of flat-release pairs at \SI{10}{m/s} and loses its lead near \SI{15}{m/s} [Fig.~\ref{fig:speed}(b)].

The six-degree-of-freedom sweep (dashed in Fig.~\ref{fig:speed}) shows no such crossing. The baguette curves coincide across the whole range in both releases, but the 6-DOF flat-release naan median grows almost linearly with launch velocity, from \SI{11.1}{m} at \SI{10}{m/s} to \SI{48.7}{m} at \SI{40}{m/s}, against \SI{18.1}{m} in the paired planar run. Its win probability against the javelin stays between 87 and $96\%$ at every sampled launch velocity, and against the helicopter at or above $94\%$: at no sampled launch velocity does a flat-released baguette of either style win most pairs.

\subsection{Effect of mass}

\begin{figure*}[t]
\includegraphics[width=\textwidth]{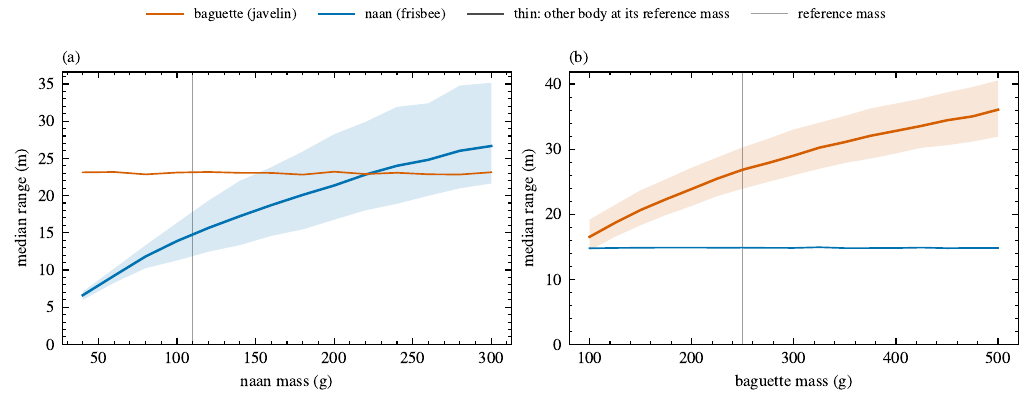}
\caption{\label{fig:mass}Mass sweeps at fixed geometry in the reduced model, for the naan at $\bar\gamma_0=14^{\circ}$ and the baguette at $\bar\gamma_0=38^{\circ}$ ($3\times10^{3}$ paired throws per point); the non-swept projectile is held at its reference mass (thin line). Grey vertical lines mark the reference masses.}
\end{figure*}

Figure~\ref{fig:mass} varies the mass of the naan at the flat release and of the baguette at the steep one, keeping the geometry fixed and scaling the moments of inertia proportionally. More mass raises both the ratio of mass to drag area, often called ballistic loading, and the angular momentum at fixed spin. In the reduced model the naan median rises from \SI{6.6}{m} at \SI{40}{g} to \SI{26.7}{m} at \SI{300}{g}; it reaches a $50\%$ win probability near \SI{210}{g} and wins $67\%$ at \SI{300}{g}. The baguette median rises from \SI{16.5}{m} at \SI{100}{g} to \SI{36.1}{m} at \SI{500}{g}, while the reference naan's share falls from $28.2\%$ at \SI{100}{g} to $10.3\%$ at \SI{125}{g} and almost nothing at \SI{250}{g}. These trends assume fixed geometry and release velocity while mass and inertia change together.

\subsection{Sensitivity to wind and estimated coefficients}

\begin{figure}[t]
\includegraphics[width=\columnwidth]{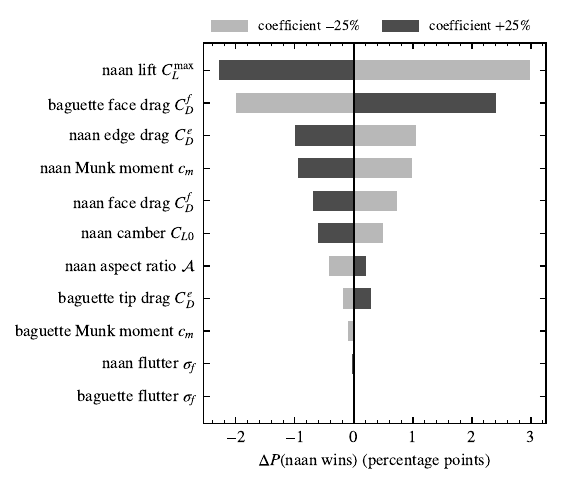}
\caption{\label{fig:sens}Sensitivity to aerodynamic coefficients within the reduced model at the reference flat release ($\bar\gamma_0=14^{\circ}$). Each coefficient is changed by $\pm25\%$ one at a time; bars show the change in paired win probability from the baseline of $11.61\%$, with identical random inputs reused for each comparison ($1.2\times10^{4}$ pairs per bar).}
\end{figure}

Because the aerodynamic coefficients are estimates rather than bread measurements, Fig.~\ref{fig:sens} changes each by $\pm25\%$ at the reference flat release. Every variant reuses the same random inputs, making its change from the baseline $P=11.61\%$ easier to distinguish from sampling noise. No single change moves the planar-model result by more than $2.99$ percentage points: the naan's maximum lift coefficient and the baguette's broadside drag matter most, while flutter amplitudes and baguette tip drag matter least. Changing the naan's $c_m$ and the baguette's broadside drag together gives a largest shift of $3.6$ points. Coefficient uncertainty of this size therefore does not reverse the four-degree-of-freedom ranking at $14^{\circ}$. The helicopter medians respond mainly to the broadside drag of the baguette: lowering or raising it by $25\%$ changes them by $+16\%$ and $-11\%$. Tip drag changes them by $\pm0.5\%$, the Munk coefficient by $\pm0.1\%$ and a fourfold variation of the rotational damping by $0.7\%$; flutter has no measurable effect. These tests do not cover the form of the equations: the 4-DOF/6-DOF discrepancy for the naan and the rotating-strip sensitivity for the helicopter come from the equations themselves.

We also replace uniform wind with the logarithmic profile of Sec.~\ref{sec:model}, at \SI{10}{m} winds of $0$, $\pm4$ and $\pm\SI{8}{m/s}$ ($1.5\times10^{4}$ paired throws per condition). Common random numbers make the still-air treatments identical ($P=11.6\%$). For uniform and sheared winds, $P$ is $41.6\%$ and $38.1\%$ with an \SI{8}{m/s} tailwind, and $1.2\%$ and $1.7\%$ with an \SI{8}{m/s} headwind. Median ranges differ by at most about \SI{1.8}{m}. The shape of the profile thus matters less than the wind velocity. In the uniform \SI{8}{m/s} tailwind the planar naan median rises from \SI{15.0}{m} to \SI{26.1}{m}, close to the baguette (\SI{28.4}{m}), and with the same headwind its median is \SI{7.2}{m}, while the baguette shortens to \SI{15.3}{m}; a \SI{4}{m/s} headwind already brings the naan median to \SI{10.9}{m}. Any field test must therefore record the wind, and a full 6-DOF wind sweep would be needed before treating these magnitudes as predictions.

\subsection{Out-of-plane release errors}\label{sec:bank}

The release model of Sec.~\ref{sec:release} accounts for variability in launch velocity, elevation, azimuth, pitch orientation and pitch rate, but restricts orientation errors to the pitch plane. A real thrower also introduces bank, a sideways tilt about the direction of flight. Rotating the body by $\phi$ about the in-plane relative wind leaves the angle of attack, drag area and lift magnitude unchanged. This rotation scales the in-plane lift by $\cos\phi$ and introduces a lateral component proportional to $\sin\phi$. We examine this effect with a separate integrator in which the pitch plane turns with the horizontal relative velocity. At $\phi=0$, the integrator reproduces the original reduced model to within \SI{2e-13}{m} over 400 naan throws at elevations of $40^{\circ}$ to $80^{\circ}$, 66 of which land behind the thrower, and gives $P=11.7\pm0.4\%$ at the reference flat release, consistent with the original ensemble. It does not replace the coupled rotational dynamics of Sec.~\ref{sec:sixdof}.

With fixed bank magnitude and random sign ($6\times10^{3}$ pairs per point), the baguette median stays between \SI{22.7}{m} and \SI{22.9}{m}. The naan median stays at \SI{15.0}{m} up to $30^{\circ}$ and falls to \SI{14.5}{m} at $45^{\circ}$, while its median absolute lateral offset grows to 1.4 and \SI{2.6}{m}; $P$ falls from $11.7\%$ to $10.9\%$. With an independent Gaussian bank draw ($1.5\times10^{4}$ pairs per point), $P$ stays at $11.8\%$ up to $\sigma_\phi=20^{\circ}$ and falls to about $11\%$ at $40^{\circ}$.

Bank error thus matters little in the reduced model, because the planar disc loses its glide attitude, and most of its lift, before tilt can redirect that lift. The fully coupled 6-DOF model can behave differently because aerodynamic moments change the bank after release, so this result is not a bound. The helicopter analogue of a bank error is a tilt of the whole spin plane, which no planar construction can represent; it is examined directly in the six-degree-of-freedom model (Sec.~\ref{sec:heliany}).

\begin{figure*}[t]
\includegraphics[width=\textwidth]{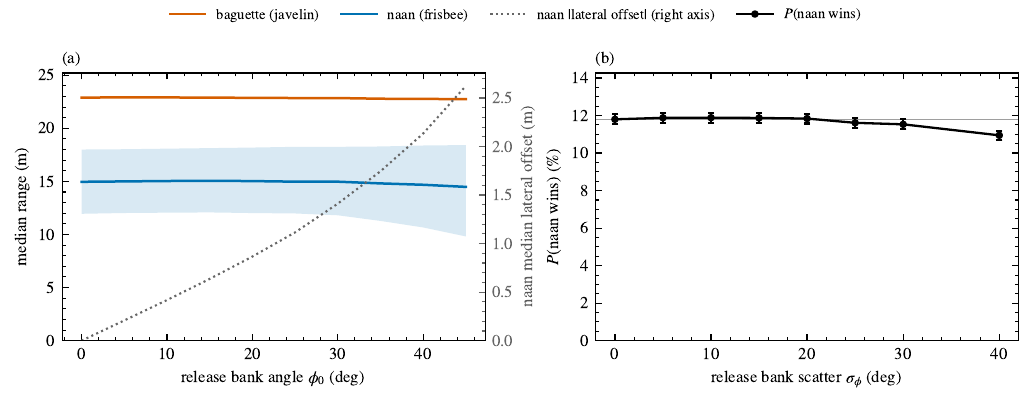}
\caption{\label{fig:bank}Out-of-plane release error at the reference flat release ($\bar\gamma_0=14^{\circ}$, $k=0.65$, $f_s=\SI{7}{rev/s}$). (a)~Median range against a bank angle of fixed magnitude $\phi_0$ and random sign applied to both projectiles ($6\times10^{3}$ paired throws per point); the shaded band is the naan interquartile range and the dotted grey curve is the median absolute lateral offset of the naan at landing on the right axis. (b)~Paired win probability when the bank angle is drawn independently for each projectile from a Gaussian of standard deviation $\sigma_\phi$ ($1.5\times10^{4}$ paired throws per point, error bars binomial, grey line the unbanked baseline).}
\end{figure*}

\subsection{Release without technique}\label{sec:naive}

All results reported so far assume that the thrower attempts a particular technique suited to the geometry of each body: aligning the baguette with its flight path as for a javelin, or orienting the naan at its trim angle and spinning it as for a flying disc. Even at $k=0$ the technique is attempted, only poorly. We now consider a thrower who attempts neither and releases the bread in a random orientation without deliberate spin. The poll did not say how the breads would be thrown, so this case is relevant to it.

To separate the effects of orientation and spin, we compare four releases with matched launch velocity and direction: the intended attitude with spin (the reference release), the intended attitude without spin, a random attitude with spin, and a random attitude without spin. For a random attitude the symmetry axis is uniform over all directions: the cosine of its angle to the velocity, which is $\cos\aoa_0$ for the baguette and $\sin\aoa_0$ for the naan, is uniform on $[-1,1]$, and the bank is uniform on $[0,2\pi)$. The random releases also have a larger pitch-rate noise, $\sigma_\omega=\SI{5.4}{rad/s}$, the value of a novice's javelin release. In four deterministic high-rate cases, reducing the time step eightfold changes the range by less than $0.001\%$. All four releases use the reduced model with the bank integrator of Sec.~\ref{sec:bank}.

\begin{figure*}[t]
\includegraphics[width=\textwidth]{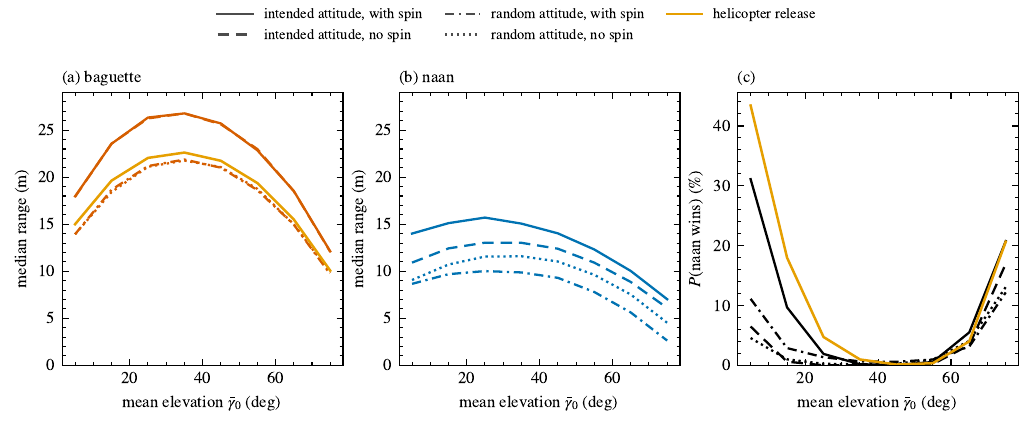}
\caption{\label{fig:naive}Release with and without technique, as a function of mean launch elevation ($4\times10^{3}$ paired throws per point and release, with shared launch velocities and directions). All curves use the reduced model. (a)~Median range of the baguette for the four releases described in the text and for the helicopter release at the same $k$ and $f_h=\SI{7}{rev/s}$. (b)~Median range of the naan. In (a) the curves coincide in pairs because the axial angular momentum imparted to the javelin-style baguette is too small to change $G$ appreciably. (c)~Paired probability that the naan outranges the baguette; the helicopter baguette is paired with the reference naan.}
\end{figure*}

Figure~\ref{fig:naive} shows the elevation sweep ($4\times10^{3}$ pairs per point and release). We also pool $2\times10^{4}$ pairs over elevations uniform on $[5^{\circ},60^{\circ}]$. Removing spin leaves the baguette essentially unchanged, whereas a random attitude lowers its pooled median from \SI{25.2}{m} to \SI{20.2}{m}. For the naan, removing spin lowers the pooled median from \SI{14.4}{m} to \SI{12.5}{m}, and a random attitude without spin gives \SI{11.0}{m}. The pooled $P$ falls from $3.06\pm0.12\%$ for the reference release to $0.06\pm0.02\%$ without spin and $0.29\pm0.04\%$ for a random attitude without spin. The full model separates the first two more sharply: over the same elevations the reference naan wins $67\pm1\%$ of $2\times10^{3}$ pairs and the unspun one $0.1\%$. The naan's advantage thus depends strongly on how it is released.

Spin given to a naan in a random attitude has a mixed effect: it lowers the pooled median from 11.0 to \SI{9.5}{m} but raises $P$ from $0.29$ to $1.23\pm0.08\%$ by lengthening the small tail of long throws, because spin can also prolong an unfavourable attitude. Landings behind the thrower need spin: they make up $6.2\%$ of throws in the reference release, $1.8\%$ for a random attitude with spin, and at most $0.1\%$ without spin.

We include the helicopter release because it is insensitive to the initial attitude. Its median lies up to \SI{1.2}{m} above that of the baguette released in a random attitude, because both respond to a similar cycle-averaged drag, and 2 to \SI{4}{m} below the reference javelin's [Fig.~\ref{fig:naive}(a)]. Pooled over elevations it reaches \SI{21.1}{m} with an interquartile range of \SI{4.2}{m}, against 5.6 and \SI{7.2}{m} for the random and the reference javelin releases. The reduced-model reference naan beats it in $6.36\pm0.17\%$ of pairs.

The poll question does not mention throwing technique, on which the outcome depends. In the full model, a naan thrown like a frisbee wins two paired throws in three across elevations from $5^{\circ}$ to $60^{\circ}$ and about nineteen in twenty when thrown flat. Over the same elevations it wins at most about one in a thousand without spin in either model, and in a random attitude without spin about three in a thousand in the reduced model. The $61{:}37$ poll verdict is therefore supported for a naan thrown the way a disc is usually thrown, and not for one released without technique.

\subsection{The full six-degree-of-freedom model}\label{sec:sixdof}

The reduced model does not solve for two rotational coordinates. The bank of the symmetry axis is held at its release value and varied separately in Sec.~\ref{sec:bank}, while the axial spin is prescribed by Eq.~\eqref{eq:spin} and enters the model only through the reduction factor $G(H)$ of Eq.~\eqref{eq:gyro}. In the full model we solve Euler's rotational equations for an axisymmetric body and represent its orientation with a quaternion, which gives thirteen state variables and no angular singularities. The effect of spin then follows from the equations, without $G(H)$. Appendix~\ref{app:sixdof} describes the formulation, tests it against analytical solutions and compares it with the eight-state version. We test all three releases and repeat the full launch-angle and launch-velocity sweeps of Figs.~\ref{fig:angle} and \ref{fig:speed} alongside the reduced model. Each 6-DOF throw is paired with a planar throw that shares its launch and release draws. In the two reference releases, rotation occurs about the symmetry axis, an effect represented in the planar model only through $G(H)$. In the helicopter release, rotation occurs about a transverse axis and is resolved by the Euler equations without a closure. Its initial spin-plane tilt $\chi$ varies from the vertical cartwheel integrated by the planar model ($\chi=0$) to a flat sidearm throw ($\chi=90^{\circ}$).

Across $2\times10^{4}$ paired trials per release, the baguette median changes from \SI{26.71}{m} to \SI{26.60}{m} at the steep release and from \SI{23.11}{m} to \SI{23.05}{m} at the flat one, differences of $0.4\%$ and $0.2\%$. Its interquartile range changes from \SI{6.24}{m} to \SI{5.96}{m} and from \SI{8.18}{m} to \SI{8.01}{m}; the median absolute lateral displacement at landing stays below \SI{0.25}{m}. The axial angular momentum of the javelin release is small compared with $H_0$, so $G\simeq1$ and the two models solve nearly the same equations.

The two models also agree for the cartwheel helicopter release. Across $8\times10^{3}$ paired trials per angle, their medians coincide to within a centimetre (22.60 versus \SI{22.60}{m} steep, 19.15 versus \SI{19.16}{m} flat), with equal interquartile ranges, and the median lateral displacement is \SI{0.03}{m}. In this release every aerodynamic torque except the flutter acts within the vertical plane, so the agreement tests the kinematics and not how well the plane is held; because both models omit local $\boldsymbol{\Omega}\times\mathbf{r}$ flow it does not validate the helicopter force closure. Laying the plane over changes the range smoothly [Fig.~\ref{fig:heli}(d)]: from cartwheel to flat sidearm the steep-release median falls from 22.6 to \SI{20.7}{m} and the flat-release one from 19.2 to \SI{18.5}{m}, by eight and four percent. The drag follows from the geometry. For uniform rotation at a fixed angle $\beta$ between the velocity and the spin plane, the angle $\delta$ between rod and wind obeys $\cos\delta=\cos\beta\cos\Omega t$, so $\langle\cos^2\delta\rangle=\tfrac12\cos^{2}\beta$ and the mean drag rises as the plane turns away from the velocity. This is not the whole force: the resolved vector lift has a generally non-zero cycle average for oblique $\beta$ (Appendix~\ref{app:closures}), and contributes to the layover trend. In the third orthogonal orientation the spin axis is horizontal and points downrange, and the rod sweeps the crossrange--vertical plane. The velocity then makes an angle $\beta=52^{\circ}$ with that plane at the steep release and $76^{\circ}$ at the flat one, so the rod stays much closer to broadside. This ``windmill'' throw [dotted lines in Fig.~\ref{fig:heli}(d)] has a median of \SI{16.3}{m} steep and \SI{14.2}{m} flat, with interquartile ranges of 1.9 and \SI{3.0}{m}. In the full model the naan beats the cartwheel helicopter in $80.0\pm0.4\%$ of steep pairs and $99.4\pm0.1\%$ of flat ones, against $0.6\pm0.1\%$ and $20.7\pm0.5\%$ in the paired planar runs.

\begin{figure}[t]
\includegraphics[width=\columnwidth]{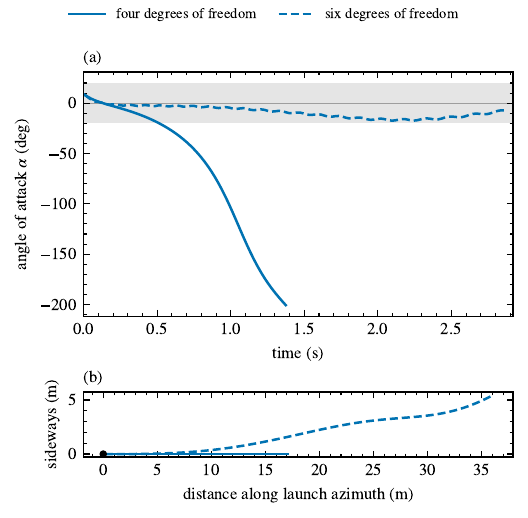}
\caption{\label{fig:sixdof}One deterministic flat release of the naan ($\bar\gamma_0=14^{\circ}$, \SI{25}{m/s}, \SI{7}{rev/s}, no flutter and no release scatter), integrated by each model from identical initial conditions. (a)~Angle of attack against time; the grey band marks $\pm20^{\circ}$. The planar model tumbles the disc through slightly more than half a turn, whereas the 6-DOF model keeps it within the band for the whole flight. (b)~Plan view of the same two flights, drawn to equal aspect. The 6-DOF disc banks, converting part of its lift into sideways motion.}
\end{figure}

For the naan the two models differ. At the steep release its median rises from \SI{14.83}{m} in the paired planar run to \SI{29.20}{m} in 6-DOF, and $P$ from $0.1\%$ to $57.1\pm0.3\%$; the 6-DOF interquartile range is \SI{9.94}{m} and the median absolute lateral displacement \SI{6.07}{m}. At the flat release the median rises from \SI{15.07}{m} to \SI{33.99}{m} and $P$ from $11.4\pm0.2\%$ to $95.2\pm0.2\%$, with a median absolute lateral displacement of \SI{5.63}{m}. No 6-DOF naan lands behind the thrower at either release. In the deterministic example of Fig.~\ref{fig:sixdof}, the planar moment accumulates entirely as pitch and drives $|\aoa|$ to $201^{\circ}$ before landing at \SI{17.1}{m}. In 6-DOF the same moment turns the spin axis sideways: the disc holds $|\aoa|$ within $17^{\circ}$ and lands \SI{36.2}{m} downrange and \SI{5.5}{m} to the side. The reduced model differs in two ways: it keeps the residual moment in the pitch plane, and it leaves the release pitch rate undamped by spin, whereas a spinning disc turns such a rate into a small nutation. Appendix~\ref{app:sixdof} separates these effects and shows that no value of $H_0$ reproduces the full model.

For a spinning disc, the choice of rotational model matters more than any $\pm25\%$ coefficient change. Repeating those changes in the 6-DOF model, one coefficient at a time for each body, keeps $P$ between 87 and $99\%$ at the flat release ($4\times10^{3}$ pairs per case). At the steep release $P$ ranges from 40 to $70\%$, so the predicted winner depends on the coefficients.

The form of the pitching moment also matters. In 6-DOF the moment sets the rate and the direction in which the spin axis precesses. Table~\ref{tab:moments} compares the reference moment with two other published Frisbee fits, extended in the same way, and with a small positive moment, $C_{M0}=+0.004$ and $C_{M\aoa}=0.06\,\mathrm{rad^{-1}}$, that pitches the disc nose-up at every small positive angle. At the flat release the naan wins $73$ to $95\%$ of paired throws with all four. At the steep release the winner changes. With each Frisbee moment the naan wins $57$ to $73\%$ of steep throws, with medians of 29 to \SI{33}{m}; with the small positive moment it wins $2.8\%$. The Frisbee moments cross zero between $9^{\circ}$ and $12^{\circ}$, near the release angle of attack, so the moment stays small and the disc banks slowly. The small positive moment has no such crossing, and the steeply thrown disc turns aside. The planar model gives the naan at most $8\%$ of steep throws and $28\%$ of flat ones with any of these moments, so none of them reconciles the two models.

The naan differs from a Frisbee, a domed disc with a deep rim. For a flat, rimless disc the moment vanishes at zero incidence by symmetry. If the constant term of the reference moment is removed, the 6-DOF naan wins $6.9\%$ of steep throws and $74\%$ of flat ones; if its sign is reversed, $34\%$ and $89\%$. We use a Frisbee moment because it is measured. The winner at the flat release is the same for every moment tested, whereas at the steep release a wind-tunnel test on a naan is needed.

\begin{table}[b]
\caption{\label{tab:moments}Six-degree-of-freedom naan with three published Frisbee moments, as tabulated in Ref.~\cite{hummel2003}, and with a small positive moment. The first row, a wind-tunnel fit by Potts and Crowther \cite{potts2002}, is the reference of this paper; the others are a fit to instrumented flights \cite{hummel2003} and a wind-tunnel fit by Stilley and Carstens. All other naan properties are unchanged. $C_{M\aoa}$ is per radian and $P$ is the paired probability of beating the javelin-thrown baguette ($4\times10^{3}$ pairs, binomial standard error at most $0.8\%$).}
\begin{ruledtabular}
\begin{tabular}{lcccccc}
 & & & \multicolumn{2}{c}{$\bar\gamma_0=38^{\circ}$} & \multicolumn{2}{c}{$\bar\gamma_0=14^{\circ}$}\\
Moment & $C_{M0}$ & $C_{M\aoa}$ & med.\ (m) & $P$ & med.\ (m) & $P$ \\
\colrule
Potts (ref.) & $-0.02$ & 0.13 & 29.1 & $57.1\%$ & 33.8 & $94.9\%$ \\
Hummel & $-0.08$ & 0.43 & 29.1 & $58.6\%$ & 28.1 & $77.9\%$ \\
Stilley & $-0.05$ & 0.25 & 32.8 & $73.3\%$ & 32.8 & $94.8\%$ \\
Positive & $+0.004$ & 0.06 & 12.3 & $2.8\%$ & 30.1 & $73.5\%$ \\
\end{tabular}
\end{ruledtabular}
\end{table}

The two models thus agree on the baguette and on an unspun naan, and disagree on a spinning one, for which we rely on the full model. Its coefficients are still borrowed from other bodies; Sec.~\ref{sec:real} compares both models with real throws.

\subsection{A helicopter throw in any plane}\label{sec:heliany}

\begin{figure*}[t]
\includegraphics[width=\textwidth]{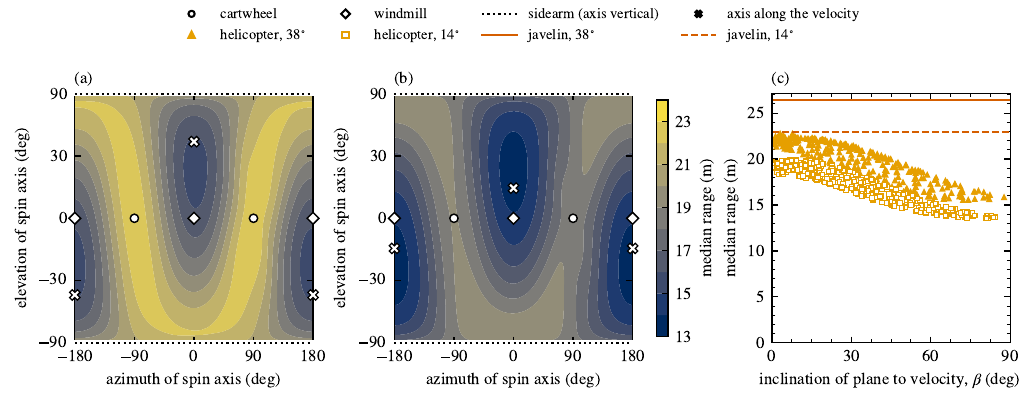}
\caption{\label{fig:heliany}Helicopter release with the rotation axis in any direction, in the six-degree-of-freedom model (\SI{7}{rev/s}, $k=0.65$). (a),(b)~Median range against the azimuth of the rotation axis, measured from downrange, and its elevation, for the steep ($38^{\circ}$) and flat ($14^{\circ}$) releases; the vertical axis is linear in the sine of the elevation, so equal areas are equally likely directions. The maps interpolate 288 directions with 400 throws each. (c)~The same medians against the angle $\beta$ between the rotation plane and the launch velocity; horizontal lines are the javelin-thrown baguette on the same launch draws.}
\end{figure*}

A helicopter throw need not be vertical. Its rotation axis can lie across the line of flight (the vertical cartwheel), point upward (the flat sidearm throw), point downrange (the windmill), or take any direction in between. We release the baguette in the 6-DOF model with its rotation axis along each of 288 directions spread evenly over the sphere, at the reference \SI{7}{rev/s} and $k=0.65$, the same 400 throws being repeated in every direction. Figure~\ref{fig:heliany} shows the result.

The median range varies from 15.6 to \SI{22.8}{m} at the steep release and from 13.5 to \SI{19.9}{m} at the flat one. None of the sampled directions reaches the javelin throw, whose medians over the same launch draws are 26.5 and \SI{22.9}{m}. The vertical cartwheel, at 22.6 and \SI{19.1}{m}, lies within \SI{0.2}{m} of the best steep direction and \SI{0.8}{m} below the best flat one. The range depends mainly on the inclination $\beta$ of the rotation plane to the velocity [Fig.~\ref{fig:heliany}(c)]. A plane that contains the velocity lets the rod present its tip twice per turn, whereas a plane square to the flight keeps it broadside throughout and costs about $30\%$ of the range. The remaining spread comes from the mean lift of an oblique plane (Appendix~\ref{app:closures}). A linear fit on $\cos^{2}\beta$ and the vertical component of that lift, both evaluated at launch, explains $98\%$ of the variance between directions at the steep release and $97\%$ at the flat one. Upward lift lengthens the flat throw and shortens the steep one, which is already higher than its best trajectory; the best flat throw therefore spins in a nearly horizontal plane tilted slightly upward.

The sense of rotation matters less. In the vertical plane, topspin gives 22.35 against \SI{22.57}{m} for backspin at the steep release and 18.38 against \SI{19.13}{m} at the flat one ($8\times10^{3}$ throws each), because the first quarter-turn of a backspinning rod lifts it and that of a topspinning rod pushes it down.

Angular momentum largely holds the plane. The median angle between the rotation axis at release and at landing is at most $12^{\circ}$ for any direction at the steep release and $9^{\circ}$ at the flat one, and the median absolute lateral displacement is at most 2.6 and \SI{1.6}{m}. If the thrower has no control over the plane and every direction is equally likely ($2\times10^{4}$ paired throws), the helicopter median falls from 22.6 to \SI{19.7}{m} steep and from 19.2 to \SI{16.9}{m} flat, a loss of about one eighth, with an interquartile range of 4.3 and \SI{5.0}{m}. The naan then wins $86.8\pm0.2\%$ of steep pairs and $99.5\pm0.1\%$ of flat ones. The helicopter range is therefore less sensitive to the initial pitch than to the inclination of the rotation plane.

\subsection{Real throws}\label{sec:real}

Breads were also thrown outdoors, in light wind. The naans were \SI{20}{cm} across and about \SI{10}{mm} thick, and weighed \SI{150}{g}. Naans and baguettes were baked at \SI{180}{\celsius} for 20 minutes to harden them. Baking removed about \SI{30}{g} of water from each naan, leaving \SI{120}{g}, and left the baguettes 20 to $30\%$ lighter than the \SI{250}{g} reference. Each bread broke after one throw, so every throw used a new one. In ten throws at elevations of $10\pm5^{\circ}$, spun like a frisbee, the naans landed 40 to \SI{60}{m} away or farther. Baguettes thrown at about $40^{\circ}$ never passed 25 to \SI{30}{m}. The distances were measured with an error of \SI{1}{m}. Launch velocity and spin were not recorded.

\begin{figure}[t]
\includegraphics[width=\columnwidth]{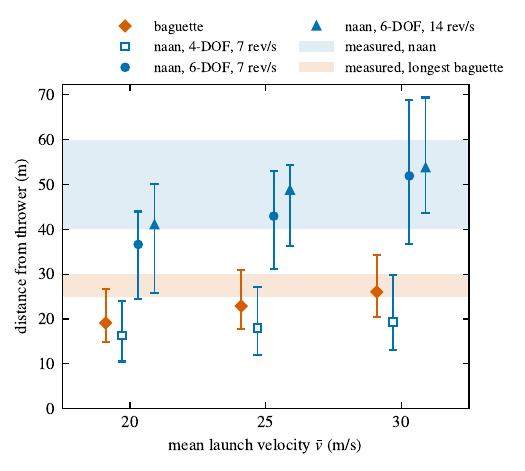}
\caption{\label{fig:real}Distances of real throws compared with the models for the breads as thrown: a naan of \SI{20}{cm}, \SI{120}{g} and \SI{10}{mm} at $10^{\circ}$, and a baguette $25\%$ lighter than the reference at $40^{\circ}$. The baguette is computed with the full model. Symbols are medians and bars cover the central $90\%$ of $2\times10^{3}$ simulated throws at mean launch velocities of 20, 25 and \SI{30}{m/s} (offset sideways for clarity). Horizontal bands mark the measured distances, 40 to \SI{60}{m} for the naan and an upper limit of 25 to \SI{30}{m} for the baguette; some naans landed beyond \SI{60}{m}. Launch velocity was not measured.}
\end{figure}

Figure~\ref{fig:real} compares these distances with both models for the breads as thrown, over a range of launch velocities and with all aerodynamic coefficients unchanged. For the full model at a nominal spin of \SI{7}{rev/s}, the naan median is 36.6, 42.9 and \SI{51.9}{m} at mean launch velocities of 20, 25 and \SI{30}{m/s}, and at \SI{25}{m/s} $68\%$ of throws reach \SI{40}{m}. At \SI{14}{rev/s} the medians are 41.0, 48.8 and \SI{53.7}{m}. The reduced model gives 16.3 to \SI{20.7}{m} over the same conditions, and at most $1.2\%$ of its throws reach \SI{40}{m}. A baguette $25\%$ lighter than the reference has medians of 19.1, 22.9 and \SI{26.0}{m} at the same three launch velocities and an elevation of $40^{\circ}$. These naans fly farther in the full model than the reference naan, whose median at \SI{25}{m/s} is \SI{33.6}{m}. Changing one property at a time gives \SI{39.0}{m} for the thickness, \SI{36.4}{m} for the diameter and \SI{34.4}{m} for the mass, so the smaller thickness, and hence edge drag, matters most.

In these throws, hardened naans thrown flat with spin travelled farther than baguettes, which is consistent with the full model for each moment of Table~\ref{tab:moments}. The reduced model does not reach the naan distances with any of these moments at the launch velocities examined: even with the small positive one, no more than $14\%$ of its throws reach \SI{40}{m}. The throws do not validate or calibrate the full model, because several combinations of launch velocity and spin give the same distance. Nor do they select a pitching moment: with the four moments the full-model median at \SI{25}{m/s} and \SI{7}{rev/s} lies between 33 and \SI{49}{m}, a spread similar to that between launch velocities of 20 and \SI{30}{m/s}. A light wind of \SI{2}{m/s} changes it by 2 to \SI{5}{m}. They do not test the steep release of a naan, and because the two breads were thrown at different elevations they are not a paired comparison. Finally, hardened bread is stiffer and lighter than bread as it is eaten.

\section{Limitations}\label{sec:limits}

The simulations are not calibrated forecasts. Their principal limitations are as follows.
\begin{enumerate}
\item \emph{Choice of rotational model.} The planar torque reduction cannot represent the sideways turning of a spinning disc's axis. For the spun naan the resulting difference exceeds Monte Carlo sampling error and every $\pm25\%$ coefficient change, so the reduced sweeps in spin, wind and mass show trends, not naan distances. The 6-DOF model uses the same uncertain aerodynamic moments, so it is not a bound either.
\item \emph{Instantaneous aerodynamic response.} The force coefficients respond immediately to $\aoa$, the quasi-steady assumption. Delayed wake effects and bread flexibility enter only through white noise of estimated amplitude, with no measured spectrum or correlation time, so individual noisy paths are possible ensemble members, not trajectory predictions. The moment closure cannot sustain autorotation, so the helicopter rotation decays; wake coupling may instead drive or damp the rotation depending on geometry and rate \cite{smith1971,iversen1979,lugt1980,skews1990}.
\item \emph{Camber and pitching moment.} The planar camber term is multiplied by the assumed factor $1-G(H)$, and the pitching moment is a sinusoid plus a constant rather than a measured curve over every orientation. Appendix~\ref{app:closures} checks the signs and bounds of the force laws, not this moment. The naan carries a moment measured on a Frisbee, a domed disc with a deep rim. Replacing it with a small positive moment reverses the winner at the steep release in the 6-DOF model (Table~\ref{tab:moments}).
\item \emph{Unmeasured bread properties.} The coefficients come from plates, cylinders, javelins and flying discs. The $\pm25\%$ analyses measure local sensitivity inside each model, not the uncertainty of choosing different equations or a different form of the moment. The real throws of Sec.~\ref{sec:real} lack launch velocity and spin and cannot fix these coefficients.
\item \emph{Release assumptions.} Equal launch-velocity distributions isolate geometry but do not imply that one thrower releases both shapes with the same launch velocity, and every distance depends on the imposed release protocol. An end-gripped helicopter release also couples centre-of-mass velocity, attitude and rotation through rigid-body kinematics, which the protocol does not model.
\item \emph{Crosswind geometry.} The 4-DOF model confines lift to the release plane. The horizontal-wind sweeps therefore test the sensitivity of the reduced model, whereas the principal still-air simulations do not rely on this approximation.
\item \emph{Rotation-coupled forces.} Both force laws use the centre-of-mass relative velocity and omit the local $\boldsymbol{\Omega}\times\mathbf{r}$ flow. Figure~\ref{fig:heli}(c) measures one quasi-steady strip correction but does not bound unsteady wake forces or Magnus-type terms, which are measurable on rotating plates \cite{iversen1979,andersen2005}.
\item \emph{Other omissions.} The models assume rigid bodies, neglect bouncing and rolling after impact, and exclude wind gusts.
\end{enumerate}
Flexibility, measured force and moment coefficients, rotational flow and gusts should be addressed experimentally before quantitative validation is claimed.

\section{Conclusions}\label{sec:concl}

A javelin-style baguette has a broad optimum near \SI{27}{m} at $30^{\circ}$--$35^{\circ}$ in both models. It soon loses its tip-first orientation. For a spinning naan the two models disagree. The reduced model confines the pitching moment to one plane, tumbles the disc and gives a median near \SI{15}{m}. In the full model the same moment makes the spin axis precess slowly, and the median at the flat release is \SI{34.0}{m}. The naan then wins $95\%$ of paired throws at $14^{\circ}$ and most throws at every elevation up to about $41^{\circ}$ and, at the flat release, at every sampled launch velocity. This requires a nominal spin above about \SI{3}{rev/s}; an unspun naan almost never wins. At the steep release the shares are close to even, and the winner depends on a pitching moment that has not been measured on bread.

In outdoor throws, hardened naans thrown near $10^{\circ}$ flew 40 to \SI{60}{m} or more, and baguettes thrown near $40^{\circ}$ never passed 25 to \SI{30}{m}. The full model reaches both at plausible launch velocities, and the reduced model falls far short for the naan. Launch velocity and spin were not recorded, so this is a consistency check and not a validation.

The helicopter throw has a median of \SI{22.6}{m} at the steep reference release, fifteen percent below the javelin's, and about half its interquartile range. At equal launch velocity and rotation above about \SI{3}{rev/s}, it is insensitive to the modelled attitude error and to the rotation rate. None of the sampled rotation planes brings its median up to the javelin's, and a plane square to the line of flight costs about $30\%$ of the range. Both models omit the local flow generated by the rotation, so these results remain to be tested.

A model that tracks orientation must define lift for every direction of the relative wind, or it cannot describe a disc that returns behind the thrower. In the full model such returns need a steeper throw than in the reduced one, and part of the motion is lateral. Field experiments should therefore record lateral displacement as well as range.

The answer to the poll depends on how each bread is thrown. For a random orientation without spin, which we tested only in the reduced model, the naan wins about three paired throws in a thousand, although the baguette loses a fifth of its range (Sec.~\ref{sec:naive}). A flat release with substantial spin gives the naan a large advantage, at the \SI{25}{m/s} of an athletic throw, somewhat below that of competitive javelin releases \cite{hubbard1984data}, and at the 10 to \SI{15}{m/s} of a casual one. So, which bread can you throw further? The naan, if you spin it and keep it below about $40^{\circ}$. The Ratho electorate, presumably voting with its own throwing abilities in mind, got it right.

The wind and mass sweeps have not been repeated with the full model. The most useful bread-specific measurement is the pitching moment of a naan-like body, which determines how quickly a spinning disc banks and which bread wins at a steep release. For the rotating rod, experiments should measure forces that account for rotation, damping and possible autorotation at flight Reynolds numbers, alongside a study that resolves the different phases of the end-gripped release. The next field experiments should throw both breads at the same elevations and record release velocity and orientation, angular velocity, wind, three-dimensional trajectory and attitude, ideally using high-frame-rate video. Other breads could then provide a useful range of masses, geometries and stiffnesses: a dense pita, a ring-shaped bagel, a twisted pretzel, a very thin tortilla and a round boule.

\section*{Data and code availability}
The arXiv source submission includes the model, Monte Carlo drivers, validation suite, raw data behind every figure, figure-generation scripts and browser simulator as ancillary files. The default seed and commands needed to regenerate each result are documented in the ancillary README.

\begin{acknowledgments}
We thank the patrons of the Edinburgh International Climbing Arena at Ratho, whose 61:37 vote provided the motivating question. Large-language-model tools assisted model development, code review, figure preparation and typesetting; the author reviewed the resulting physics, code and text and remains responsible for them. We thank PJ Zrelak (USGS) and Gen for their help in conducting the experiments. This work was supported by UKRI through a NERC Independent Research Fellowship (NE/V014242/1). E.C.P.B. was selected for Anthropic's AI for Science Program, which provided Claude usage credits.
\end{acknowledgments}

\appendix

\section{The complete reduced model and its checks}\label{app:closures}

Aerodynamic coefficients are generally reported and validated over the narrow range of angles at which a projectile is designed to fly. The bodies studied here routinely leave that range. A naan released edge-on flutters to broadside within a few tenths of a second, while a steeply thrown naan can reverse its horizontal velocity and turn through more than a full rotation before landing. The untrained release of Sec.~\ref{sec:naive} samples the initial orientations of both bodies uniformly over all directions. The force laws must therefore remain bounded and have the correct sign at every orientation. In this appendix we assemble the complete reduced model, delve into the behaviour of its force laws over the full range of angles, and compare them with a published fit for flying discs and with an area-based drag model for javelins. A script distributed with the code checks these properties at one-degree spacing over $\aoa\in[-180^{\circ},180^{\circ}]$, generates the data plotted in Fig.~\ref{fig:closures}, and exits with an error if any check fails.

\subsection{Equations of the complete reduced model}

The complete system of equations integrated here for either body, with $\gamma$ defined by Eq.~\eqref{eq:gamma}, $\aoa=\theta-\gamma$, $s=|\bm{v}_r|$ and $\hat{\bm{n}}$ defined by Eq.~\eqref{eq:lifthat}, is
\begin{align}
\mathrm{d}\bm{x} &= \bm{v}\,\mathrm{d}t, \qquad \mathrm{d}\theta = \omega\,\mathrm{d}t, \label{eq:appkin}\\
\mathrm{d}\bm{v} &= \left[-g\hat{\bm{z}} - \frac{\rho s}{2m}\,[A\Cd](\aoa)\,\bm{v}_r
   + \frac{\rho s^{2} A_f}{2m}\,\Cl(\aoa)\,\hat{\bm{n}}\right]\mathrm{d}t, \label{eq:appmom}\\
\mathrm{d}\omega ={}& \frac{\rho s^{2} A_f \ell}{2 I_t}
   \big(c_{m}\sin 2\aoa + c_{m0}\big)\,G(t)\,\mathrm{d}t \nonumber\\
   &- \frac{\rho C_{r} A_f \ell^{3}}{16 I_t}\,
   \omega|\omega|\,\mathrm{d}t
   + \sigma_f sG(t)\,\mathrm{d}W_t,
\label{eq:apppitch}
\end{align}
completed by the three coefficient relations
\begin{align}
\Cl(\aoa) &= \Cl^{\max}\sin 2\aoa + \Cl^{0}\big[1-G(t)\big]\cos\aoa, \label{eq:applift}\\
[A\Cd](\aoa) &= A_e\Cd^{e}\cos^{2}\aoa
   + A_f\left(\Cd^{f}\sin^{2}\aoa + \frac{\Cl^{2}(\aoa)}{\pi\mathcal{A}}\right), \label{eq:appdrag}\\
G(t) &= \left[1+\left(\frac{I_s S_0\,e^{-t/\tau}}{H_0}\right)^{\!2}\,\right]^{-1} , \label{eq:appgyro}
\end{align}
where $W_t$ denotes the Wiener process defined above and $S_0$ denotes the release spin prescribed in Sec.~\ref{sec:release}. Equations~\eqref{eq:appkin}--\eqref{eq:appgyro} constitute the complete reduced model. Its parameters are the body properties of Table~\ref{tab:props}, the release conditions of Table~\ref{tab:release} and the constants $\rho$, $g$, $C_r$, $H_0$ and $\tau$.

The force laws in Eqs.~\eqref{eq:applift} and \eqref{eq:appdrag} differ from simpler alternatives in two respects. First, they account for the drag associated with producing lift through the term $\Cl^{2}/(\pi\mathcal{A})$, assuming unit span efficiency and using the face area as the reference area, as for $\Cd^{f}$. At the naan's steady-glide angle of $9^{\circ}$, producing lift accounts for $0.051$ of the total face-area-referenced drag coefficient of $0.185$, or more than one quarter of the total drag. Second, the camber term includes the factor $\cos\aoa$. Whereas the flat-plate term $\sin 2\aoa$ has a period of $180^{\circ}$, giving a symmetric body the same load at $\aoa$ and $\aoa+180^{\circ}$, the camber term has a period of $360^{\circ}$. It changes sign upon inversion, accounting for the cambered face now lying on the opposite side of the flow. An inverted disc at the same geometric incidence of $9^{\circ}$ therefore produces $\Cl=0.107$ rather than $0.450$, as the camber contribution opposes the flat-plate lift.

Two choices for the naan are not covered by the coefficient sweeps, so we test them in both models with $6\times10^{3}$ common draws per case. First, the constant moment $c_{m0}$ is multiplied by $\cos\aoa$, so that it vanishes at broadside, reverses on inversion and does no net work over a revolution. The naan median then changes by at most \SI{0.1}{m} and $P$ by at most $0.2$ percentage points at the reference spin, at both releases. Second, the aspect ratio is set to $\ell^2/A_f=1.67$. The medians rise by 0.1 to \SI{0.4}{m} and $P$ changes by at most $2.1$ points. Neither choice affects the conclusions.

\subsection{Behaviour over the whole attitude circle}

\begin{figure*}[t]
\includegraphics[width=\textwidth]{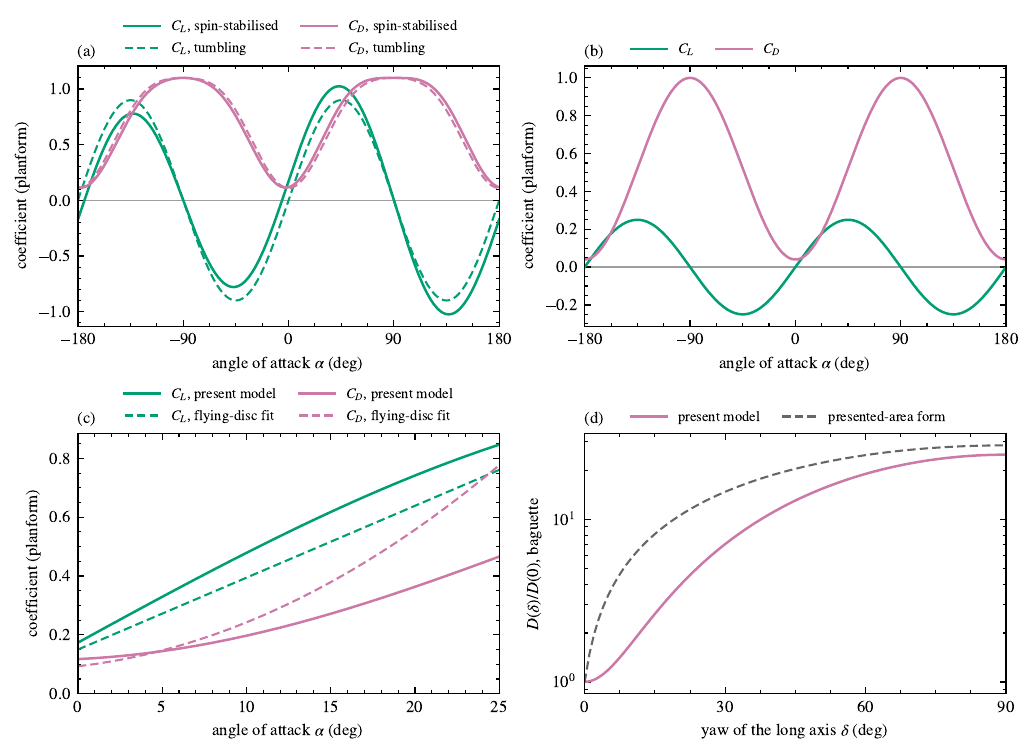}
\caption{\label{fig:closures}Checks of the aerodynamic force laws. (a)~Naan lift and drag coefficients, both referenced to the face area, over every orientation, spin-stabilised (solid, $G=0.0357$) and tumbling (dashed, $G=1$). (b)~The same for the baguette, whose camber term is zero so that the two spin states coincide. (c)~The spin-stabilised disc model compared with the flying-disc lift and drag fits of Ref.~\cite{hummel2003} as reported by Ref.~\cite{morrison2005}, over $0\le\aoa\le25^{\circ}$. (d)~Baguette drag divided by its tip-first value as the long axis turns away from the flow, comparing Eq.~\eqref{eq:appdrag} with an area-based model used in javelin studies \cite{hatton2005}; note the logarithmic vertical axis.}
\end{figure*}

Figures~\ref{fig:closures}(a) and \ref{fig:closures}(b) present the force laws over the full range of orientations. For the disc, they distinguish the spin-stabilised state ($G=G_{\mathrm{ref}}=0.0357$, corresponding to the reference release of \SI{7}{rev/s} and $k=0.65$) from the tumbling state ($G=1$). The two states coincide for the cylinder because its camber term is zero. We check four properties at each of the $361$ sampled orientations, and quote extrema on this one-degree grid.

First, the drag area remains strictly positive. Normalised by the face area, it reaches a minimum of $0.114$ for the spinning disc, comprising the edge-on value of $0.110$ and the additional drag associated with residual camber lift. The corresponding tip-first value for the baguette is $0.0399$. The maximum occurs at broadside, with values of $1.100$ for the disc and $1.000$ for the cylinder. The drag thus never becomes a thrust. For a uniform tumble, the mean drag coefficient referenced to the face area is $0.706$ for the disc and $0.521$ for the cylinder. 

Second, the lift coefficient remains bounded: $|\Cl|<1.5$, with observed maxima of $1.025$ for the spun disc (at $\aoa=43^{\circ}$), $0.900$ for the tumbling disc and $0.250$ for the baguette.

Third, lift vanishes exactly at broadside, $\Cl(\pm 90^{\circ})=0$, because both $\sin 2\aoa$ and $\cos\aoa$ vanish there. Adding a constant camber offset without accounting for orientation would violate this property. A spinning disc presenting its full face to the flow would then keep its whole camber lift. In the reduced model a steeply thrown naan often turns through broadside, so this would bias its range.

A baguette in a tumbling or helicopter flight responds to the cycle averages of these laws. Without camber, and for $\aoa$ uniform over the circle, the average of Eq.~\eqref{eq:appdrag} is $\tfrac12 A_e\Cd^{e}+A_f\big(\tfrac12\Cd^{f}+\Cl^{\max\,2}/(2\pi\mathcal{A})\big)$, which for the baguette is \SI{0.0203}{m^2}: $52\%$ of the broadside area $A_f\Cd^{f}$ and $13.1$ times the tip-first area $A_e\Cd^{e}$. The scalar coefficient $\Cl^{\max}\sin 2\aoa$ averages to zero, but the resolved lift direction rotates with the rod, so the vector force need not. For uniform rotation in a fixed plane, with $\mathsf{P}$ the projection onto that plane, $\hat{\mathbf v}$ the unit relative velocity and $q=\tfrac12\rho s^2$ the dynamic pressure, the six-degree-of-freedom law gives
\begin{equation}
\left\langle\mathbf F_L\right\rangle=qA_f\Cl^{\max}\left[\mathsf{P}\hat{\mathbf v}-(\hat{\mathbf v}\!\cdot \mathsf{P}\hat{\mathbf v})\hat{\mathbf v}\right],
\end{equation}
whose magnitude is $qA_f\Cl^{\max}\sin\beta\cos\beta$. It vanishes when the plane contains the velocity, as in the cartwheel ($\beta=0$), and when it is square to it ($\beta=90^{\circ}$), but not in between. The trends of Secs.~\ref{sec:sixdof} and \ref{sec:heliany} therefore combine this lift with the closed-form drag geometry; neither is a rotation-induced Magnus force, which is absent from the model and can be measurable for rotating plates \cite{iversen1979}.

Fourth, inversion reverses the camber lift, from $\Cl(0)=+0.174$ to $\Cl(180^{\circ})=-0.174$. Turning a spinning disc beyond broadside also produces negative lift, $\Cl(100^{\circ})=-0.338$, so in forward flight the lift of the overturned disc acts downwards. A force law that generated upward lift on an inverted or broadside disc would overestimate the range of tumbling flights.

\subsection{Comparison with a flying-disc fit}

Linear lift and quadratic drag laws are commonly fitted to wind-tunnel measurements on flying discs: $\Cl = C_{L0}+C_{L\aoa}\aoa$ and $\Cd = C_{D0}+C_{D\aoa}(\aoa-\aoa_0)^{2}$, with minimum drag occurring at a small negative angle of attack. For the comparison in Fig.~\ref{fig:closures}(c), we use the coefficients of Ref.~\cite{hummel2003}, as reported in Ref.~\cite{morrison2005}: $C_{L0}=0.15$, $C_{L\aoa}=1.4\,\mathrm{rad^{-1}}$, $C_{D0}=0.08$, $C_{D\aoa}=2.72\,\mathrm{rad^{-2}}$ and $\aoa_0=-4^{\circ}$.

The agreement is closer in lift than in drag. The model's lift slope at zero angle of attack is $1.800\,\mathrm{rad^{-1}}$ against $1.400\,\mathrm{rad^{-1}}$, and its lift at that angle is $0.174$ against $0.150$; the maximum lift difference over the fitted range is $0.104$. At $25^{\circ}$ the model drag is $0.466$ against $0.777$, and the best glide ratio is $2.43$ rather than $1.86$. The model therefore favours the disc near its best glide by underestimating drag. This bias should not be assumed to cancel the much larger difference between the 4-DOF and 6-DOF models, which reverses the paired winner at both reference releases. Both uncertainties require measurements.

The fitted curves cannot replace Eqs.~\eqref{eq:applift} and \eqref{eq:appdrag}. Extrapolating the quadratic drag law beyond the measured range gives unbounded drag coefficients: $\Cd=2.07$ at $\aoa=45^{\circ}$ and $7.40$ at $90^{\circ}$, compared with the bounded values of $0.87$ and $1.10$ in the present model. A flat plate normal to the flow has a measured coefficient near $1.1$. In the reduced model the naan often exceeds $25^{\circ}$ and can pass through every orientation, so the fits would be used far outside their range.

\subsection{Comparison with an area-based slender-body model}

Models of javelin and dart flight often calculate the drag of a slender body from the area presented to the flow. For a cylinder of radius $\epsilon$ and length $L$ inclined at an angle $\delta$ to the flow, one such formulation is $D\propto\pi\epsilon^{2}+4L\epsilon\sin\delta$ \cite{hatton2005}. The side-on contribution in this model increases linearly with $\sin\delta$. Equation~\eqref{eq:appdrag}, by contrast, resolves a normal force into lift and drag, giving a side-on drag contribution proportional to $\sin^{2}\delta$. Figure~\ref{fig:closures}(d) compares these formulations for the baguette, normalising each by its corresponding tip-first drag.

At broadside the two models agree to within fourteen percent, giving drag ratios of $25.1$ and $28.6$. At small yaw they differ strongly: at $\delta=5^{\circ}$ the area-based model gives $3.40$ against $1.18$ here, a factor of nearly three in total drag. The linear law applies the full broadside drag coefficient to the projected outline as soon as the body turns away from tip-first flight, whereas the present model weights that contribution by $\sin^{2}\delta$. The quadratic dependence is better supported for a slender body at small incidence and is consistent with the flat-plate normal-force decomposition that produces Eqs.~\eqref{eq:appdrag} and \eqref{eq:lifthat}. The choice nonetheless affects the result: the baguette spends its early, fast, nearly aligned flight at small $\delta$, so the linear law would roughly triple its drag during that phase and shorten its range. Relative to these published models, the disc force law therefore favours the naan and the slender-body law favours the baguette.

\subsection{What these checks establish}

The \emph{force} laws remain bounded and have the correct signs at every sampled orientation. The checks do not establish bread-specific coefficients, validate the assumed spin-dependent reduction of camber by $G$, or test the pitching moment against a measured curve over every orientation, because no such measurements exist. The $\pm25\%$ study quantifies local sensitivity within the reduced model but does not bound the larger disagreement between the 4-DOF and 6-DOF models. The two models also treat the camber terms differently: the planar camber lift carries the factor $1-G$, and the planar constant moment does not reverse when the disc turns over, whereas in the full model both offsets are fixed to the body. We therefore remove them when checking one implementation against the other in Appendix~\ref{app:sixdof}.

\section{The full six-degree-of-freedom model}\label{app:sixdof}

The thirteen states integrated by the model describe position, velocity, orientation and the angular velocity $(p,q,r)$ measured in the body frame. Orientation is represented by a quaternion, which describes a three-dimensional rotation without the singularities associated with some angle descriptions. Taking the symmetry axis $\hat{\bm{e}}_3$ as the third body axis and writing the inertia as $\operatorname{diag}(I_t,I_t,I_s)$, the rotational dynamics follow Euler's equations for an axisymmetric body,
\begin{equation}
I_t\dot p = M_1+(I_t-I_s)qr,\;\,
I_t\dot q = M_2+(I_s-I_t)rp,\;\,
I_s\dot r = M_3 .
\label{eq:euler}
\end{equation}
We advance the entire system, including the standard rotation equation for the quaternion, using the same fourth-order Runge--Kutta method and time step as in the reduced model. After each step, the quaternion is normalised to unit length. The drag is that of Eq.~\eqref{eq:drag}. With $c=\hat{\bm{v}}_r\!\cdot\!\hat{\bm{e}}_3$, $\bm{w}_\perp=\hat{\bm{e}}_3-c\,\hat{\bm{v}}_r$, $q=\tfrac12\rho s^2$, and $\varsigma=1$ for the baguette and $-1$ for the naan, the lift and the pitching moment are
\begin{align}
\bm{F}_L &= qA_f\big(2\varsigma\,\Cl^{\max}c+\Cl^{0}\big)\,\bm{w}_\perp ,\label{eq:lift6}\\
\bm{M} &= qA_f\ell\left(2\varsigma\,c_m c+\frac{c_{m0}}{|\bm{w}_\perp|}\right)\hat{\bm{v}}_r\times\hat{\bm{e}}_3 .\label{eq:mom6}
\end{align}
Their magnitudes are those of Eqs.~\eqref{eq:lift} and \eqref{eq:pitch} with $G=0$ in the camber lift and no attenuation of the moment, and $\Cl$ in the drag is $|\bm{F}_L|/(qA_f)$. Both offsets are fixed to the body and reverse when it turns over. The moment is set to zero when $\hat{\bm{e}}_3$ is parallel to the wind, where its direction is undefined. The rotational damping of Eq.~\eqref{eq:pitch} acts on the transverse angular velocity. The axial torque $M_3=-I_s r/\tau$ reproduces Eq.~\eqref{eq:spin} exactly, giving both models the same spin history. The effect of spin on the rotation enters through the coupling terms in Eq.~\eqref{eq:euler}. The random flutter torque acts without reduction about both transverse axes.

The verification suite accompanies the code and tests the equations used in the simulations. Without normalisation, the quaternion norm drifts by $4.1\times10^{-6}$ over a \SI{3}{s} flight at \SI{44}{rad/s}. Setting the aerodynamic areas to zero recovers the vacuum parabola to a relative error of $1.2\times10^{-14}$. Rotation without external torque has an exact solution. In the body frame, the transverse angular velocity rotates at $(I_s-I_t)S/I_t$, while the symmetry axis rotates about the fixed angular-momentum vector at $|\bm{H}|/I_t$. After \SI{1.7}{s}, the model recovers both phases to better than $6\times10^{-10}$\,rad and conserves the cone half-angle, rotational energy and $|\bm{H}|$ to better than $2\times10^{-14}$. Standard time-step refinement against a solution computed at $\Delta t/64$ gives convergence orders of 4.02 and 3.92 for the full aerodynamic system.

As a further check on the implementation, we wrote a second 6-DOF program in a different language and with a different formulation: a rotation matrix instead of a quaternion, the angular momentum in the fixed frame instead of body rates, and an adaptive eighth-order integrator. Over 160 flights without flutter, covering all three releases, their landing points agree with those of the production code to within \SI{6e-6}{m}.

We compare the two formulations directly under conditions in which they describe the same physical system: zero axial spin, for which $G=1$ and no attenuation is applied, and zero camber offsets. In this limit, the thirteen-state and eight-state baguette trajectories agree to $3.49\times10^{-9}$, $2.18\times10^{-10}$ and $1.36\times10^{-11}$\,m at $\Delta t=6$, 3 and \SI{1.5}{ms}, respectively. The observed convergence order of 4.00 is that expected of two discretisations of the same equations. For the disc, the corresponding differences are $4.06\times10^{-5}$, $4.10\times10^{-6}$ and $9.5\times10^{-8}$\,m, with observed convergence orders of 3.3 and 5.4. The order is irregular for the tumbling disc, whose neighbouring solutions diverge, but the difference vanishes as the time step decreases. The helicopter release extends the comparison to rapid transverse rotation. At \SI{7}{rev/s}, the two formulations agree to $2.9\times10^{-4}$, $3.8\times10^{-5}$ and $4.4\times10^{-6}$\,m over \SI{0.8}{s} at the same three time steps. We also verify the exact initialisation of the layover, windmill and free-axis releases: at $\chi=90^{\circ}$ the spin axis is vertical and the long axis is horizontal, whereas in the windmill orientation the spin axis points downrange and the long axis lies crosswise. These orientations are recovered to $2\times10^{-16}$ for arbitrary launch azimuth.

We next ask whether another planar attenuation could reproduce the full model, using $4\times10^{3}$ common draws per case. Varying $H_0$ from $6\times10^{-4}$ to $\SI{6e-2}{kg.m^2.s^{-1}}$, which changes $G$ at release from $4\times10^{-4}$ to $0.79$, moves the planar naan median between 13.2 and \SI{17.1}{m} at the steep release and between 12.7 and \SI{20.9}{m} at the flat one, against 29.1 and \SI{33.8}{m} in the full model. Even without any aerodynamic torque ($G\to0$) the planar medians are only 17.2 and \SI{21.2}{m}, because the release pitch rate, which $G$ does not reduce, keeps turning the disc. Without torque and with $\omega_0=0$, the attitude is truly fixed: the flat median rises to \SI{32.7}{m}, close to the full model, but the steep one falls to \SI{8.2}{m}, because a disc held at a steep attitude stalls. Removing the pitch rate alone, with the reference $G$, gives 16.1 and \SI{16.8}{m}. The planar deficit at the flat release therefore comes from the torque and the pitch rate together, both of which the full model turns into slow or small motions of the spin axis, and no fixed attitude reproduces both releases. Across the 6-DOF ensembles, the median largest $|\aoa|$ is $17.8^{\circ}$ flat and $22.3^{\circ}$ steep.

Three further checks concern the numerical and modelling choices of the full model. The deterministic range is \SI{36.2369}{m} at $\Delta t=\SI{12}{ms}$, \SI{36.2396}{m} at \SI{6}{ms} and \SI{36.2398}{m} at both 3 and \SI{1.5}{ms}. Removing the constant offsets of lift and moment gives \SI{32.80}{m} instead of \SI{36.24}{m}, still twice the planar range. Over $3\times10^{3}$ trials the median is \SI{33.97}{m} with flutter and \SI{34.00}{m} without. The 6-DOF gain is thus converged in the time step and does not require these offsets or flutter.

\bibliographystyle{apsrev4-2}
\bibliography{references}

\begin{thebibliography}{26}%
\makeatletter
\providecommand \@ifxundefined [1]{%
 \@ifx{#1\undefined}
}%
\providecommand \@ifnum [1]{%
 \ifnum #1\expandafter \@firstoftwo
 \else \expandafter \@secondoftwo
 \fi
}%
\providecommand \@ifx [1]{%
 \ifx #1\expandafter \@firstoftwo
 \else \expandafter \@secondoftwo
 \fi
}%
\providecommand \natexlab [1]{#1}%
\providecommand \enquote  [1]{``#1''}%
\providecommand \bibnamefont  [1]{#1}%
\providecommand \bibfnamefont [1]{#1}%
\providecommand \citenamefont [1]{#1}%
\providecommand \href@noop [0]{\@secondoftwo}%
\providecommand \href [0]{\begingroup \@sanitize@url \@href}%
\providecommand \@href[1]{\@@startlink{#1}\@@href}%
\providecommand \@@href[1]{\endgroup#1\@@endlink}%
\providecommand \@sanitize@url [0]{\catcode `\\12\catcode `\$12\catcode
  `\&12\catcode `\#12\catcode `\^12\catcode `\_12\catcode `\%12\relax}%
\providecommand \@@startlink[1]{}%
\providecommand \@@endlink[0]{}%
\providecommand \url  [0]{\begingroup\@sanitize@url \@url }%
\providecommand \@url [1]{\endgroup\@href {#1}{\urlprefix }}%
\providecommand \urlprefix  [0]{URL }%
\providecommand \Eprint [0]{\href }%
\providecommand \doibase [0]{https://doi.org/}%
\providecommand \selectlanguage [0]{\@gobble}%
\providecommand \bibinfo  [0]{\@secondoftwo}%
\providecommand \bibfield  [0]{\@secondoftwo}%
\providecommand \translation [1]{[#1]}%
\providecommand \BibitemOpen [0]{}%
\providecommand \bibitemStop [0]{}%
\providecommand \bibitemNoStop [0]{.\EOS\space}%
\providecommand \EOS [0]{\spacefactor3000\relax}%
\providecommand \BibitemShut  [1]{\csname bibitem#1\endcsname}%
\let\auto@bib@innerbib\@empty
\bibitem [{\citenamefont {Frohlich}(1984)}]{frohlich1984}%
  \BibitemOpen
  \bibfield  {author} {\bibinfo {author} {\bibfnamefont {C.}~\bibnamefont
  {Frohlich}},\ }\href {https://doi.org/10.1119/1.13883} {\bibfield  {journal}
  {\bibinfo  {journal} {American Journal of Physics}\ }\textbf {\bibinfo
  {volume} {52}},\ \bibinfo {pages} {325} (\bibinfo {year} {1984})}\BibitemShut
  {NoStop}%
\bibitem [{\citenamefont {Cohen}\ \emph {et~al.}(2015)\citenamefont {Cohen},
  \citenamefont {Darbois~Texier}, \citenamefont {Qu\'er\'e},\ and\
  \citenamefont {Clanet}}]{cohen2015}%
  \BibitemOpen
  \bibfield  {author} {\bibinfo {author} {\bibfnamefont {C.}~\bibnamefont
  {Cohen}}, \bibinfo {author} {\bibfnamefont {B.}~\bibnamefont
  {Darbois~Texier}}, \bibinfo {author} {\bibfnamefont {D.}~\bibnamefont
  {Qu\'er\'e}},\ and\ \bibinfo {author} {\bibfnamefont {C.}~\bibnamefont
  {Clanet}},\ }\href {https://doi.org/10.1088/1367-2630/17/6/063001} {\bibfield
   {journal} {\bibinfo  {journal} {New Journal of Physics}\ }\textbf {\bibinfo
  {volume} {17}},\ \bibinfo {pages} {063001} (\bibinfo {year}
  {2015})}\BibitemShut {NoStop}%
\bibitem [{\citenamefont {Hubbard}\ and\ \citenamefont
  {Rust}(1984)}]{hubbard1984data}%
  \BibitemOpen
  \bibfield  {author} {\bibinfo {author} {\bibfnamefont {M.}~\bibnamefont
  {Hubbard}}\ and\ \bibinfo {author} {\bibfnamefont {H.~J.}\ \bibnamefont
  {Rust}},\ }\href {https://doi.org/10.1016/0021-9290(84)90107-6} {\bibfield
  {journal} {\bibinfo  {journal} {Journal of Biomechanics}\ }\textbf {\bibinfo
  {volume} {17}},\ \bibinfo {pages} {769} (\bibinfo {year} {1984})}\BibitemShut
  {NoStop}%
\bibitem [{\citenamefont {Hubbard}(1984)}]{hubbard1984sim}%
  \BibitemOpen
  \bibfield  {author} {\bibinfo {author} {\bibfnamefont {M.}~\bibnamefont
  {Hubbard}},\ }\href {https://doi.org/10.1016/0021-9290(84)90108-8} {\bibfield
   {journal} {\bibinfo  {journal} {Journal of Biomechanics}\ }\textbf {\bibinfo
  {volume} {17}},\ \bibinfo {pages} {777} (\bibinfo {year} {1984})}\BibitemShut
  {NoStop}%
\bibitem [{\citenamefont {Best}\ \emph {et~al.}(1995)\citenamefont {Best},
  \citenamefont {Bartlett},\ and\ \citenamefont {Sawyer}}]{best1987}%
  \BibitemOpen
  \bibfield  {author} {\bibinfo {author} {\bibfnamefont {R.~J.}\ \bibnamefont
  {Best}}, \bibinfo {author} {\bibfnamefont {R.~M.}\ \bibnamefont {Bartlett}},\
  and\ \bibinfo {author} {\bibfnamefont {R.~A.}\ \bibnamefont {Sawyer}},\
  }\href {https://doi.org/10.1123/jab.11.4.371} {\bibfield  {journal} {\bibinfo
   {journal} {Journal of Applied Biomechanics}\ }\textbf {\bibinfo {volume}
  {11}},\ \bibinfo {pages} {371} (\bibinfo {year} {1995})}\BibitemShut
  {NoStop}%
\bibitem [{\citenamefont {Hummel}(2003)}]{hummel2003}%
  \BibitemOpen
  \bibfield  {author} {\bibinfo {author} {\bibfnamefont {S.~A.}\ \bibnamefont
  {Hummel}},\ }\emph {\bibinfo {title} {Frisbee Flight Simulation and Throw
  Biomechanics}},\ \href
  {https://research.engineering.ucdavis.edu/biosport/sample-page/test-page-1/frisbee-flight-simulation-and-throw-biomechanics/}
  {Master's thesis},\ \bibinfo  {school} {University of California, Davis}
  (\bibinfo {year} {2003})\BibitemShut {NoStop}%
\bibitem [{\citenamefont {Potts}\ and\ \citenamefont
  {Crowther}(2002)}]{potts2002}%
  \BibitemOpen
  \bibfield  {author} {\bibinfo {author} {\bibfnamefont {J.~R.}\ \bibnamefont
  {Potts}}\ and\ \bibinfo {author} {\bibfnamefont {W.~J.}\ \bibnamefont
  {Crowther}},\ }in\ \href {https://doi.org/10.2514/6.2002-3150} {\emph
  {\bibinfo {booktitle} {20th AIAA Applied Aerodynamics Conference}}},\
  \bibinfo {series and number} {\bibinfo {number} {AIAA 2002-3150}}\ (\bibinfo
  {address} {St.\ Louis, MO},\ \bibinfo {year} {2002})\BibitemShut {NoStop}%
\bibitem [{\citenamefont {Crowther}\ and\ \citenamefont
  {Potts}(2007)}]{crowther2007}%
  \BibitemOpen
  \bibfield  {author} {\bibinfo {author} {\bibfnamefont {W.~J.}\ \bibnamefont
  {Crowther}}\ and\ \bibinfo {author} {\bibfnamefont {J.~R.}\ \bibnamefont
  {Potts}},\ }\href {https://doi.org/10.1007/BF02844198} {\bibfield  {journal}
  {\bibinfo  {journal} {Sports Engineering}\ }\textbf {\bibinfo {volume}
  {10}},\ \bibinfo {pages} {3} (\bibinfo {year} {2007})}\BibitemShut {NoStop}%
\bibitem [{\citenamefont {Mahadevan}\ \emph {et~al.}(1999)\citenamefont
  {Mahadevan}, \citenamefont {Ryu},\ and\ \citenamefont
  {Samuel}}]{mahadevan1999}%
  \BibitemOpen
  \bibfield  {author} {\bibinfo {author} {\bibfnamefont {L.}~\bibnamefont
  {Mahadevan}}, \bibinfo {author} {\bibfnamefont {W.~S.}\ \bibnamefont {Ryu}},\
  and\ \bibinfo {author} {\bibfnamefont {A.~D.~T.}\ \bibnamefont {Samuel}},\
  }\href {https://doi.org/10.1063/1.869919} {\bibfield  {journal} {\bibinfo
  {journal} {Physics of Fluids}\ }\textbf {\bibinfo {volume} {11}},\ \bibinfo
  {pages} {1} (\bibinfo {year} {1999})}\BibitemShut {NoStop}%
\bibitem [{\citenamefont {Andersen}\ \emph {et~al.}(2005)\citenamefont
  {Andersen}, \citenamefont {Pesavento},\ and\ \citenamefont
  {Wang}}]{andersen2005}%
  \BibitemOpen
  \bibfield  {author} {\bibinfo {author} {\bibfnamefont {A.}~\bibnamefont
  {Andersen}}, \bibinfo {author} {\bibfnamefont {U.}~\bibnamefont
  {Pesavento}},\ and\ \bibinfo {author} {\bibfnamefont {Z.~J.}\ \bibnamefont
  {Wang}},\ }\href {https://doi.org/10.1017/S002211200500594X} {\bibfield
  {journal} {\bibinfo  {journal} {Journal of Fluid Mechanics}\ }\textbf
  {\bibinfo {volume} {541}},\ \bibinfo {pages} {65} (\bibinfo {year}
  {2005})}\BibitemShut {NoStop}%
\bibitem [{\citenamefont {Lugt}(1983)}]{lugt1983}%
  \BibitemOpen
  \bibfield  {author} {\bibinfo {author} {\bibfnamefont {H.~J.}\ \bibnamefont
  {Lugt}},\ }\href {https://doi.org/10.1146/annurev.fl.15.010183.001011}
  {\bibfield  {journal} {\bibinfo  {journal} {Annual Review of Fluid
  Mechanics}\ }\textbf {\bibinfo {volume} {15}},\ \bibinfo {pages} {123}
  (\bibinfo {year} {1983})}\BibitemShut {NoStop}%
\bibitem [{\citenamefont {Hess}(1968)}]{hess1968}%
  \BibitemOpen
  \bibfield  {author} {\bibinfo {author} {\bibfnamefont {F.}~\bibnamefont
  {Hess}},\ }\href {https://doi.org/10.1038/scientificamerican1168-124}
  {\bibfield  {journal} {\bibinfo  {journal} {Scientific American}\ }\textbf
  {\bibinfo {volume} {219}},\ \bibinfo {pages} {124} (\bibinfo {year}
  {1968})}\BibitemShut {NoStop}%
\bibitem [{\citenamefont {Azuma}\ \emph {et~al.}(2004)\citenamefont {Azuma},
  \citenamefont {Beppu}, \citenamefont {Ishikawa},\ and\ \citenamefont
  {Yasuda}}]{azuma2004}%
  \BibitemOpen
  \bibfield  {author} {\bibinfo {author} {\bibfnamefont {A.}~\bibnamefont
  {Azuma}}, \bibinfo {author} {\bibfnamefont {G.}~\bibnamefont {Beppu}},
  \bibinfo {author} {\bibfnamefont {H.}~\bibnamefont {Ishikawa}},\ and\
  \bibinfo {author} {\bibfnamefont {K.}~\bibnamefont {Yasuda}},\ }\href
  {https://doi.org/10.2514/1.11157} {\bibfield  {journal} {\bibinfo  {journal}
  {Journal of Guidance, Control, and Dynamics}\ }\textbf {\bibinfo {volume}
  {27}},\ \bibinfo {pages} {545} (\bibinfo {year} {2004})}\BibitemShut
  {NoStop}%
\bibitem [{\citenamefont {Lorenz}(2006)}]{lorenz2006}%
  \BibitemOpen
  \bibfield  {author} {\bibinfo {author} {\bibfnamefont {R.~D.}\ \bibnamefont
  {Lorenz}},\ }\href@noop {} {\emph {\bibinfo {title} {Spinning Flight:
  Dynamics of Frisbees, Boomerangs, Samaras, and Skipping Stones}}}\ (\bibinfo
  {publisher} {Springer},\ \bibinfo {address} {New York},\ \bibinfo {year}
  {2006})\BibitemShut {NoStop}%
\bibitem [{\citenamefont {Smith}(1971)}]{smith1971}%
  \BibitemOpen
  \bibfield  {author} {\bibinfo {author} {\bibfnamefont {E.~H.}\ \bibnamefont
  {Smith}},\ }\href {https://doi.org/10.1017/S0022112071002738} {\bibfield
  {journal} {\bibinfo  {journal} {Journal of Fluid Mechanics}\ }\textbf
  {\bibinfo {volume} {50}},\ \bibinfo {pages} {513} (\bibinfo {year}
  {1971})}\BibitemShut {NoStop}%
\bibitem [{\citenamefont {Iversen}(1979)}]{iversen1979}%
  \BibitemOpen
  \bibfield  {author} {\bibinfo {author} {\bibfnamefont {J.~D.}\ \bibnamefont
  {Iversen}},\ }\href {https://doi.org/10.1017/S0022112079000641} {\bibfield
  {journal} {\bibinfo  {journal} {Journal of Fluid Mechanics}\ }\textbf
  {\bibinfo {volume} {92}},\ \bibinfo {pages} {327} (\bibinfo {year}
  {1979})}\BibitemShut {NoStop}%
\bibitem [{\citenamefont {Skews}(1990)}]{skews1990}%
  \BibitemOpen
  \bibfield  {author} {\bibinfo {author} {\bibfnamefont {B.~W.}\ \bibnamefont
  {Skews}},\ }\href {https://doi.org/10.1017/S0022112090000611} {\bibfield
  {journal} {\bibinfo  {journal} {Journal of Fluid Mechanics}\ }\textbf
  {\bibinfo {volume} {217}},\ \bibinfo {pages} {33} (\bibinfo {year}
  {1990})}\BibitemShut {NoStop}%
\bibitem [{\citenamefont {Richards}\ \emph {et~al.}(2008)\citenamefont
  {Richards}, \citenamefont {Williams}, \citenamefont {Laing}, \citenamefont
  {McCarty},\ and\ \citenamefont {Pond}}]{richards2008}%
  \BibitemOpen
  \bibfield  {author} {\bibinfo {author} {\bibfnamefont {P.~J.}\ \bibnamefont
  {Richards}}, \bibinfo {author} {\bibfnamefont {N.}~\bibnamefont {Williams}},
  \bibinfo {author} {\bibfnamefont {B.}~\bibnamefont {Laing}}, \bibinfo
  {author} {\bibfnamefont {M.}~\bibnamefont {McCarty}},\ and\ \bibinfo {author}
  {\bibfnamefont {M.}~\bibnamefont {Pond}},\ }\href
  {https://doi.org/10.1016/j.jweia.2008.02.060} {\bibfield  {journal} {\bibinfo
   {journal} {Journal of Wind Engineering and Industrial Aerodynamics}\
  }\textbf {\bibinfo {volume} {96}},\ \bibinfo {pages} {2188} (\bibinfo {year}
  {2008})}\BibitemShut {NoStop}%
\bibitem [{\citenamefont {Taddeucci}\ \emph {et~al.}(2017)\citenamefont
  {Taddeucci}, \citenamefont {Alatorre-Ibarg\"uengoitia}, \citenamefont
  {Cruz-V\'azquez}, \citenamefont {Del~Bello}, \citenamefont {Scarlato},\ and\
  \citenamefont {Ricci}}]{taddeucci2017}%
  \BibitemOpen
  \bibfield  {author} {\bibinfo {author} {\bibfnamefont {J.}~\bibnamefont
  {Taddeucci}}, \bibinfo {author} {\bibfnamefont {M.~A.}\ \bibnamefont
  {Alatorre-Ibarg\"uengoitia}}, \bibinfo {author} {\bibfnamefont
  {O.}~\bibnamefont {Cruz-V\'azquez}}, \bibinfo {author} {\bibfnamefont
  {E.}~\bibnamefont {Del~Bello}}, \bibinfo {author} {\bibfnamefont
  {P.}~\bibnamefont {Scarlato}},\ and\ \bibinfo {author} {\bibfnamefont
  {T.}~\bibnamefont {Ricci}},\ }\href {https://doi.org/10.1002/2017RG000564}
  {\bibfield  {journal} {\bibinfo  {journal} {Reviews of Geophysics}\ }\textbf
  {\bibinfo {volume} {55}},\ \bibinfo {pages} {675} (\bibinfo {year}
  {2017})}\BibitemShut {NoStop}%
\bibitem [{\citenamefont {Bertin}(2017)}]{bertin2017}%
  \BibitemOpen
  \bibfield  {author} {\bibinfo {author} {\bibfnamefont {D.}~\bibnamefont
  {Bertin}},\ }\href {https://doi.org/10.1002/2016JB013320} {\bibfield
  {journal} {\bibinfo  {journal} {Journal of Geophysical Research: Solid
  Earth}\ }\textbf {\bibinfo {volume} {122}},\ \bibinfo {pages} {1126}
  (\bibinfo {year} {2017})}\BibitemShut {NoStop}%
\bibitem [{\citenamefont {Munk}(1924)}]{munk1924}%
  \BibitemOpen
  \bibfield  {author} {\bibinfo {author} {\bibfnamefont {M.~M.}\ \bibnamefont
  {Munk}},\ }\href@noop {} {\emph {\bibinfo {title} {The Aerodynamic Forces on
  Airship Hulls}}},\ \bibinfo {type} {Tech. Rep.}\ \bibinfo {number} {NACA
  Report 184}\ (\bibinfo  {institution} {National Advisory Committee for
  Aeronautics},\ \bibinfo {year} {1924})\BibitemShut {NoStop}%
\bibitem [{\citenamefont {Hoerner}(1965)}]{hoerner1965}%
  \BibitemOpen
  \bibfield  {author} {\bibinfo {author} {\bibfnamefont {S.~F.}\ \bibnamefont
  {Hoerner}},\ }\href@noop {} {\emph {\bibinfo {title} {Fluid-Dynamic Drag}}}\
  (\bibinfo  {publisher} {Hoerner Fluid Dynamics},\ \bibinfo {address}
  {Bakersfield, CA},\ \bibinfo {year} {1965})\BibitemShut {NoStop}%
\bibitem [{\citenamefont {Press}\ \emph {et~al.}(2007)\citenamefont {Press},
  \citenamefont {Teukolsky}, \citenamefont {Vetterling},\ and\ \citenamefont
  {Flannery}}]{press2007}%
  \BibitemOpen
  \bibfield  {author} {\bibinfo {author} {\bibfnamefont {W.~H.}\ \bibnamefont
  {Press}}, \bibinfo {author} {\bibfnamefont {S.~A.}\ \bibnamefont
  {Teukolsky}}, \bibinfo {author} {\bibfnamefont {W.~T.}\ \bibnamefont
  {Vetterling}},\ and\ \bibinfo {author} {\bibfnamefont {B.~P.}\ \bibnamefont
  {Flannery}},\ }\href@noop {} {\emph {\bibinfo {title} {Numerical Recipes: The
  Art of Scientific Computing}}},\ \bibinfo {edition} {3rd}\ ed.\ (\bibinfo
  {publisher} {Cambridge University Press},\ \bibinfo {year}
  {2007})\BibitemShut {NoStop}%
\bibitem [{\citenamefont {Lugt}(1980)}]{lugt1980}%
  \BibitemOpen
  \bibfield  {author} {\bibinfo {author} {\bibfnamefont {H.~J.}\ \bibnamefont
  {Lugt}},\ }\href {https://doi.org/10.1017/S0022112080000924} {\bibfield
  {journal} {\bibinfo  {journal} {Journal of Fluid Mechanics}\ }\textbf
  {\bibinfo {volume} {99}},\ \bibinfo {pages} {817} (\bibinfo {year}
  {1980})}\BibitemShut {NoStop}%
\bibitem [{\citenamefont {Morrison}(2005)}]{morrison2005}%
  \BibitemOpen
  \bibfield  {author} {\bibinfo {author} {\bibfnamefont {V.~R.}\ \bibnamefont
  {Morrison}},\ }\href
  {https://web.mit.edu/womens-ult/www/smite/frisbee_physics.pdf} {\bibfield
  {journal} {\bibinfo  {journal} {Electronic Journal of Classical Mechanics and
  Relativity}\ } (\bibinfo {year} {2005})},\ \bibinfo {note} {physics
  Department, Mount Allison University, Sackville, New Brunswick}\BibitemShut
  {NoStop}%
\bibitem [{\citenamefont {Hatton}(2005)}]{hatton2005}%
  \BibitemOpen
  \bibfield  {author} {\bibinfo {author} {\bibfnamefont {L.}~\bibnamefont
  {Hatton}},\ }\href {https://www.leshatton.org/Documents/jav2005a_paper.pdf}
  {\emph {\bibinfo {title} {The physics and mathematics of javelin
  throwing}}},\ \bibinfo {type} {Tech. Rep.}\ (\bibinfo  {institution}
  {University of Kingston},\ \bibinfo {year} {2005})\ \bibinfo {note}
  {unpublished technical report}\BibitemShut {NoStop}%
\end{thebibliography}%

\end{document}